\documentclass[fleqn,usenatbib]{mnras}
\usepackage{newtxtext,newtxmath}
\usepackage[T1]{fontenc}

\usepackage{bm}
\usepackage{comment}
\usepackage[normalem]{ulem}
\usepackage{orcidlink}
\usepackage{xcolor}
\usepackage{cleveref}
\crefname{figure}{Fig.}{Figs.}
\Crefname{figure}{Figure}{Figures}
\crefname{section}{Section}{Sections}
\crefname{subsection}{Section}{Sections}
\crefname{subsubsection}{Section}{Sections}
\crefname{appendix}{Appendix}{Appendices}
\crefname{equation}{equation}{equations}
\Crefname{equation}{Equation}{Equations}

\DeclareRobustCommand{\VAN}[3]{#2}
\let\VANthebibliography\thebibliography
\def\thebibliography{\DeclareRobustCommand{\VAN}[3]{##3}\VANthebibliography}
\newcommand{\hkpc}{\ensuremath{\,h^{-1}\,\mathrm{kpc}}}
\newcommand{\hMpc}{\ensuremath{\,h^{-1}\,\mathrm{Mpc}}}
\newcommand{\hMsun}{\ensuremath{\,h^{-1}\,\mathrm{M}_\odot}}
\newcommand{\Jdir}{\ensuremath{\hat{\mathbf{J}}}}

\newcommand{\JL}{\ensuremath{\hat{\mathbf{J}}_{\rm L}}}   
\newcommand{\FE}{\ensuremath{\hat{\mathbf{F}}}}           
\newcommand{\aE}{\ensuremath{\hat{\mathbf{a}}}}           
\newcommand{\DE}{\ensuremath{D_\perp}}                    

\newcommand{\JLJE}{\ensuremath{\JL\cdot\hat{\mathbf{J}}_{\rm E}}}
\newcommand{\AEFE}{\ensuremath{\aE\cdot\FE}}
\newcommand{\JF}{\ensuremath{\Jdir\cdot\FE}}
\usepackage{graphicx}	
\usepackage{amsmath}	
\title[Halo dynamics around umbilic filaments]{Halo dynamics around umbilic filaments: dependence on filament size and formation time}
\author[P. L\'opez et al.]{
Pablo L\'opez\orcidlink{0000-0002-9596-9812},$^{1,2}$\thanks{E-mail: plopez@unc.edu.ar}
Benjamin Hertzsch\orcidlink{0009-0006-6231-8905},$^{3}$
Job Feldbrugge\orcidlink{0000-0003-2414-8707}$^{4,5}$
\\
$^{1}$Observatorio Astronómico de Córdoba, Universidad Nacional de Córdoba (UNC), Francisco N. Laprida 854, Córdoba, Argentina\\
$^{2}$Instituto de Astronomía Teórica y Experimental, CONICET-UNC, Laprida 922, Córdoba, Argentina\\
$^{3}$University of Edinburgh, Higgs Centre for Theoretical Physics, James Clerk Maxwell Building, Edinburgh EH9 3FD, UK\\
$^{4}$Leung Center for Cosmology and Particle Astrophysics,
National Taiwan University, No. 1, Sec. 4, Roosevelt Road, Taipei 10617, Taiwan\\
$^{5}$Institute for Advanced Study, 1 Einstein Drive, Princeton, NJ 08540, USA
}
\date{Accepted XXX. Received YYY; in original form ZZZ}
\pubyear{\the\year{}}
\begin{document}
\label{firstpage}
\pagerange{\pageref{firstpage}--\pageref{lastpage}}
\maketitle
\begin{abstract}
The angular momentum of dark matter haloes is closely linked to the large-scale structure in which they form, yet the role of filament properties is hard to isolate in standard simulations. We study how the kinematics, spin, shape and orientation of haloes depend on the size and collapse time of the surrounding filament. We embed a proto-umbilic filament of the caustic skeleton formalism, with prescribed size, collapse time and orientation, at the centre of Gaussian initial conditions by constraining the eigenvalues of the Hessian of the displacement potential, and evolve the resulting $N$-body simulations with the GADGET-4 code. We run 99 realisations per parameter combination, which yields a paired design that isolates the effect of each filament property. The filament scale is the main parameter controlling the response of the haloes: for the larger scale, the infall towards the filament is stronger and the imprint on halo properties is clearer and extends to larger distances. The infall perpendicular to the filament does not depend on halo mass, but the response of the internal properties does. For the larger scale, the spin parameter close to the filament increases more for lower-mass haloes, whose shapes do not change and which partially lose the memory of their initial spin direction, while the most massive haloes become more triaxial, are elongated along the filament, have their spin perpendicular to it and largely retain their initial spin direction. The collapse time has a weaker effect, mostly on orientation-related signals such as the spin--filament alignment.
\end{abstract}

\section{Introduction}
\label{sec:intro}

Over the past several decades, cosmological redshift surveys have opened up our view of the Universe on the largest scales. By observing millions of individual galaxies and estimating their distances using redshift measurements, we have unveiled an intricate web consisting of empty voids, thin walls, elongated filaments and dense clusters \citep{JoeveerEinastoTago1977, Bond+:1996, WeygaertBond2008, Cautun+2014}. The CfA2 survey first exposed the web-like arrangement of galaxies \citep[e.g.][]{LapparentGellerHuchra1986}. Later surveys, including 2dFGRS, the SDSS, 2MASS and GAMA \citep{Colless+2003,SDSS2004,Huchra+2012,Liske:2015}, then confirmed it as a fundamental feature of cosmic structure. Probing the galaxy distribution at greater cosmic depths, surveys such as VIPERS~\citep{Vipers+2013} have shown that the cosmic web has persisted over a sizeable span of cosmic time, highlighting its origin in the primordial fluctuations imprinted on the cosmic microwave background.

The galaxies and associated haloes not only trace the geometry of the cosmic web, but are influenced by its presence. The orientation of haloes with respect to the web has been extensively studied with $N$-body simulations. The major axes of haloes tend to be aligned with the filaments in which they are embedded \citep[e.g.][]{AragonCalvo+:2007, Libeskind+:2013, ForeroRomero+:2014, Punya+:2018}, while the orientation of their spins depends on mass: the spins of low-mass haloes tend to be parallel to the filament axis, whereas those of high-mass haloes tend to be perpendicular to it, a transition known as the spin flip \citep[e.g.][]{AragonCalvo+:2007, Codis+:2012, Libeskind+:2013, Punya+:2018, Punya+:2019, Lopez+:2019, Lopez+:2021}. This behaviour has been connected to the vorticity of the flow around filaments, to mergers and to anisotropic accretion along them \citep[e.g.][]{Laigle+:2015, Codis+:2015}, and similar spin swings driven by mergers have been found for galaxies \citep[e.g.][]{Dubois+:2014, Welker+:2014}.

In the standard picture, the angular momentum of haloes originates from the coupling between the tidal field and the inertia of the proto-haloes, a process described by tidal torque theory (TTT) \citep{Peebles:1969, Doroshkevich:1970, White:1984}. Because the theory ties the spin to the tidal tensor, the spin directions of galaxies correlate with the local shear and in principle trace the tidal field \citep{Lee&Pen:2000}. This theory gives a reasonable description of the amplitude of the spin, and its departures from the median prediction are correlated with the clustering and large-scale environment of the haloes \citep{Lopez+:2019}, but it predicts a fixed spin direction. Simulations show instead that the direction deviates from the TTT prediction \citep[e.g.][]{Porciani+:2002a, Lopez+:2021}, that the discrepancies emerge at relatively early times \citep{Lopez+:2025}, and that the spin drifts systematically towards perpendicularity with respect to the forming filament \citep[e.g.][]{Punya+:2021, Lopez:2024}. Recent work following the time evolution of the alignments with filaments shows that they change with time and that major mergers can reorient spins \citep{Tobar+:2026}.

Fewer studies have focused on the kinematics of haloes and matter around filaments. The peculiar velocities of haloes tend to be aligned with the filament axis \citep{ForeroRomero+:2014, Punya+:2018}, and the infall onto filaments has been characterised through stacked velocity profiles, which have a well-defined shape that is nearly universal across filaments of very different linear mass density \citep{Odekon+:2022}. In cluster--cluster filaments, the infall velocities follow a cross-like pattern near the saddle point and are perpendicular to the filament spine when approaching from low-density regions \citep{Pereyra+:2020}, and in the outskirts of galaxy clusters both gas and dark matter collapse towards the filament spines \citep{Rost+:2021}. Observations of galaxy filaments between pairs of clusters report a split infall flow along the filament \citep{Yao+:2026}. The dark matter around filaments has also been found to rotate around them, with some coherence along the filament \citep{Xia+:2021}. More recently, the infall onto filaments has been analysed in filament-centred frames, showing that mass accretion rates are suppressed starting at the filament outskirts and that the evolution of halo spin alignments departs from a random walk \citep{Jhee+:2026}, and the relative scalings of anisotropic infall have been derived theoretically in terms of the Lagrangian scales of the filament and of the halo \citep{Shim+:2026}.

Observations and simulations that include baryons provide complementary evidence. Spin alignments of galaxies with filaments have been detected in redshift surveys \citep{Tempel+:2013, Tempel&Libeskind:2013} and with integral-field spectroscopy, where a transition in the spin orientation with respect to filaments has been found \citep{Welker+:2020}. In hydrodynamical simulations, galaxy spins are predominantly perpendicular to filaments at all masses \citep{Punya+:2019}, and observations of the HI gas of an individual filament report a spin alignment of its galaxies and a velocity gradient along the filament \citep{Xu+:2026}. Beyond orientations, the properties of galaxies depend on their position in the cosmic web,  {as has been systematically demonstrated in a recent series of simulation-based analyses \citep{Metuki+2015, Xu+2020, Hasan+2023, Yu+2025, NandiPandeySarkar2026}. In particular, in the IllustrisTNG simulations,} galaxies in the shorter, thicker and denser filaments identified from the formation of the cosmic web are redder, more quenched and more metal-rich than galaxies in the longer and thinner ones \citep{Hertzsch+:2026b}. {Moreover, \citet{SotoSuarez+:2026} analysed the TNG300 simulation to demonstrate that galaxy bias depends on the position in the cosmic web.}

Filaments are identified in simulations and surveys with a variety of methods, which differ in what they define as a filament, and the works cited above rely on different ones. DisPerSE \citep{Sousbie:2011, Sousbie+:2011} and related skeleton-based methods use discrete Morse theory and persistence to trace the structure that connects density maxima through saddle points, and have been used to study the alignments of haloes and galaxies with filaments \citep[e.g.][]{Codis+:2012, Dubois+:2014, Welker+:2014, Laigle+:2015, Welker+:2020, Jhee+:2026}. {The multiscale morphology filter (MMF) NEXUS(+) \citep{AragonCalvo+:2007, Cautun+:2013} classifies the web with a morphological analysis based on the Hessian of the density field over a range of cosmic scales.} It underlies many of the spin-filament studies discussed above \citep[e.g.][]{Punya+:2018, Punya+:2019, Punya+:2021, Lopez+:2021, Lopez:2024}. {Other studies rely on the eigenvalues} of the tidal or velocity shear tensors \citep{Libeskind+:2013, ForeroRomero+:2014}, on the Bisous model \citep{Tempel&Libeskind:2013, Tempel+:2014, Tempel+:2016}, which fits a marked point process of cylinders to the galaxy distribution, or on graph-based methods such as SEMITA \citep{Pereyra+:2020}, which connects galaxy clusters through a minimal spanning tree.

Comparisons between methods show that they agree on the identification of some features of the web \citep{Libeskind+:2018}, but that the filaments they identify differ, and so do their statistical properties \citep{Rost+:2020}. Even within a single method, the filaments that are recovered depend on the parameters adopted and on the density of the tracers used \citep{GalarragaEspinosa+:2020, GalarragaEspinosa+:2024}. Some trends, such as the spin alignments of haloes and galaxies, can nevertheless be qualitatively robust between two finders \citep{Punya+:2019}, but in general the properties attributed to the haloes and galaxies in filaments can depend on the finder used.

Despite this progress, it remains hard to isolate the role of the filament itself. Whatever the method, filaments are identified from the evolved (or observed) distribution of matter, where the scale, the formation time and the orientation of a filament come together with a particular surrounding environment and halo population, and cannot be varied independently. This makes it difficult to study systematically how halo properties depend on the characteristics of the filament, or even to tell which effects are due to the filament itself. Controlled experiments, such as moving a halo relative to its filament while keeping its initial conditions fixed, have shown that the orientations of the spin and shape of Milky Way-mass haloes are strongly affected by the filament, while the halo mass is not \citep{Storck+:2024}.

Our approach differs from the methods above in that it is grounded in the formation process of the filaments themselves. As the cosmic web forms, the dark matter sheet undergoes shell-crossing and folds onto itself. {These folding events, known as caustics, are fully classified in catastrophe theory by an exhaustive list of seven caustics  (carrying names such as `cusp', `swallowtail' and `umbilic'), giving rise to the \emph{caustic skeleton} model of the cosmic web \citep{Arnold+:1982, Feldbrugge+:2018}}. In this classification, the walls, filaments and nodes correspond to different types of caustics. {A particular prediction of the theory is that the cosmic filaments come in two distinct families}: \emph{swallowtail} filaments, which form long and elongated structures, and \emph{umbilic} filaments, which are shorter, thicker and denser \citep{Feldbrugge+:2018, Hertzsch+:2026b, Read+:2026}; {for details, see the forthcoming study by \cite{HertzschFeldbruggeWeygaert2026}.} Because the classification is defined on the map from the initial to the final positions of the matter, it identifies filaments without density thresholds or persistence levels and, in particular, it allows us to locate the proto-filament in the initial conditions, where its formation time and length scale are explicit parameters. This is what allows us to build simulations in which we impose the filament and vary these parameters in a controlled way, as we describe in \cref{sec:methods}.

\subsubsection*{Scope of this work}

In this paper, we present the first systematic study of the kinematics, spin, shape and orientation of haloes in the vicinity of umbilic filaments as a function of the formation time and length scale of the filament. We focus on umbilic filaments, the most pronounced filaments of the caustic skeleton, which we characterise by their formation time $b_\mathrm{c}$, the time at which their mass elements first shell-cross in the Zel'dovich approximation, and by the smoothing scale $\sigma$ of the displacement potential, which sets their length scale. We use this to develop a series of constrained $N$-body simulations, in which we impose the filament in the initial conditions for different values of $b_\mathrm{c}$ and $\sigma$, and draw many independent realisations of each combination. In each simulation the filament forms at a known location and with a known orientation, so that we can measure the properties of the haloes relative to its axis and compare, for a given filament scale and formation time, haloes of different mass and at different distances from the filament. We measure how the peculiar velocities, spin parameters, shapes and orientations of the haloes depend on their distance to the filament, on their mass, and on the scale and formation time of the filament, and, by comparing with the initial conditions, how much of the initial direction of their angular momentum they retain.

This paper is organised as follows. In \cref{sec:methods}, we introduce the caustic skeleton and the umbilic filaments, and describe how we impose them in the initial conditions of the constrained $N$-body simulations. In \cref{sec:filament_pop}, we describe the $N$-body simulations, the dark matter filaments that form in them and the population of haloes around them. \Cref{sec:infall_kinematics} studies the motion of the haloes relative to the filament, and \cref{sec:spin_shape} studies their spin parameter and shape. In \cref{sec:alignments}, we present the alignment of the halo spin and major axis with the filament axis, and the memory of the initial angular-momentum direction. We summarise our results and conclude in \cref{sec:conclusions}.

\section{Caustic skeleton and umbilic filaments}\label{sec:methods}

This paper focuses on the dynamics of haloes around cosmic filaments. We analyse the dark matter and halo distributions in a catalogue of constrained $N$-body simulations, where the initial conditions include a proto-filamentary region associated with the umbilic catastrophe with a specified orientation, formation time and length scale. In this section, we briefly describe the mathematical definition of umbilic filaments in caustic skeleton theory and outline the generation of the Gaussian initial conditions. For more details, we refer to \cite{Feldbrugge+:2018, Feldbrugge&vandeWeygaert:2023, Hertzsch+:2026a}.  {For a dedicated discussion of constrained simulations for umbilic filament formation, see the forthcoming study by \cite{HertzschFeldbruggeWeygaert2026}.}

In caustic skeleton theory, we study the formation of the cosmic web in terms of a set of increasingly intricate foldings of the three-dimensional dark matter sheet in six-dimensional phase space. During shell-crossing, the dark matter sheet folds over in a fold caustic, bounding regions with different numbers of streams. {The fold caustic can crease into a cusp caustic, which we associate with the walls of the cosmic web}. When the cusp walls fold over, they form the swallowtail filaments, and where the collapse along two directions coincides, they form the umbilic filaments. Both filaments can again fold into the butterfly and parabolic umbilic caustics, respectively, that are associated with the nodes of the cosmic web. For a detailed analysis, we refer to \citet{Arnold+:1982}, \citet{Hidding+:2014} and \citet{Feldbrugge+:2018}.

\begin{figure*}
    \centering
    \includegraphics[width=\textwidth]{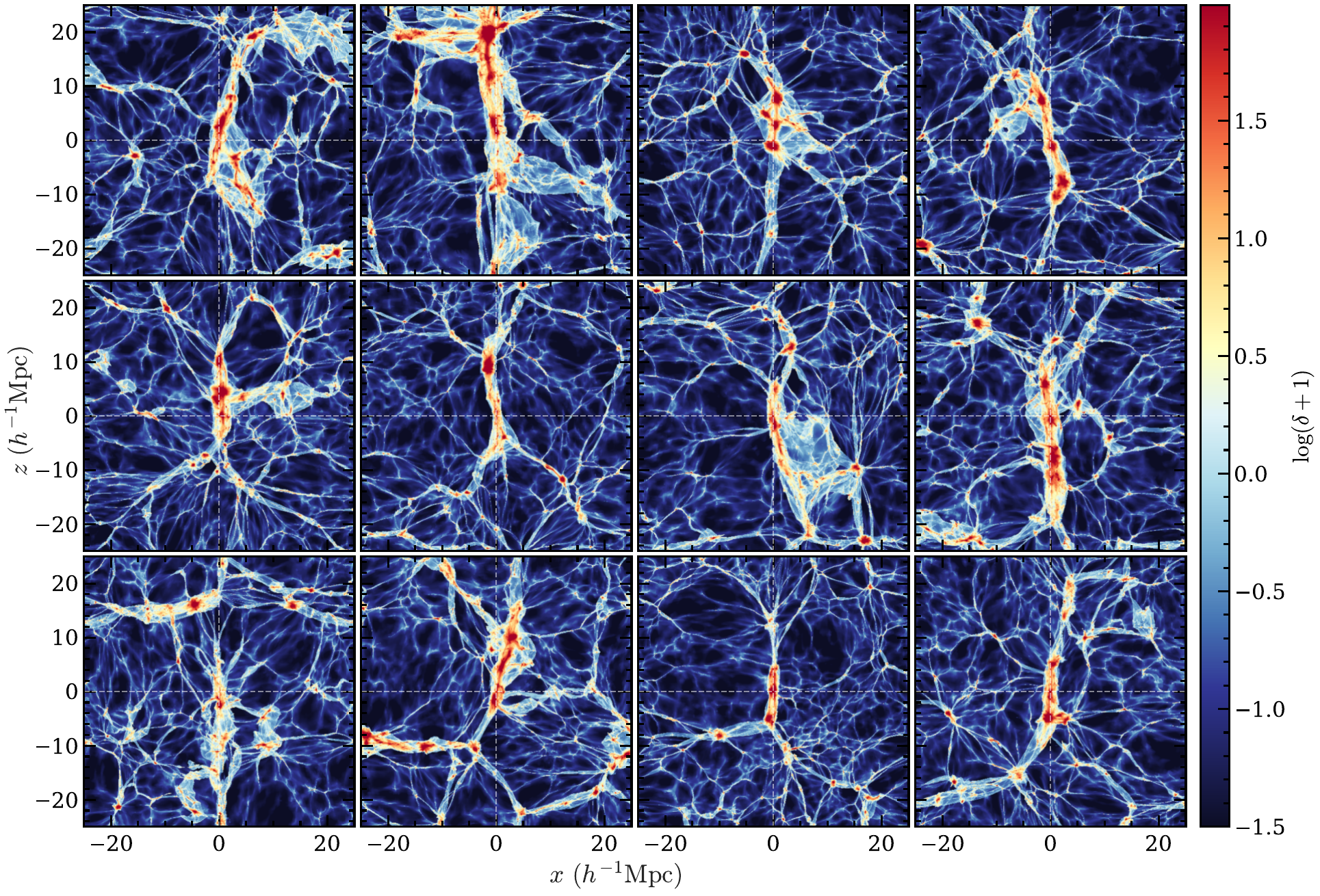}
    \caption{Density field around the imposed filament for 12 realisations, randomly selected out of the 99 run with $\sigma=2.0\hMpc$, $b_\mathrm{c}=0.9$. Each panel shows a slab of thickness $10\hMpc$ along $y$.}
    \label{fig:random_yslice}
\end{figure*}

To track these caustics in large-scale structure formation, we adopt a Lagrangian perspective on fluid dynamics. We trace the evolution of a mass element over time through the Lagrangian map
\begin{align}
    \bm{x}_t(\bm{q}) = \bm{q} + \bm{s}_t(\bm{q})\,,
\end{align}
mapping the initial position $\bm{q}$ to the position $\bm{x}_t(\bm{q})$ at time $t$, executing a displacement $\bm{s}_t(\bm{q})$. As the mass element evolves, it stretches and rotates while preserving its mass. The divergence and convergence of the mass elements govern the present-day density 
\begin{equation}
    \rho_t(\bm{x}') = \sum_{\bm{q} \in \bm{x}_t^{-1}(\bm{x}')} \frac{\bar{\rho}}{|\det\nabla_{\bm{q}}\bm{x}_t(\bm{q})|} \,,
\end{equation}
where the dark matter density in a multi-stream region arises as a sum over different density contributions from the points arriving at $\bm{x}'$ at time $t$. Concretely, while the voids remain as single-stream regions, the overdense cosmic web forms as a multi-stream network. Each point in the walls, filaments and clusters consists of several mass elements streaming to the same final position. Shell-crossing is mathematically defined as the positions for which the denominator vanishes, $\det \nabla_{\bm{q}}\bm{x}_t(\bm{q}) = 0$, and the density spikes. This folding process is rigorously described in caustic skeleton theory, applying catastrophe theory to the cosmic web.

\subsection{Umbilic filaments in the Zel'dovich approximation}
Caustic skeleton theory classifies the cosmic web for any Lagrangian map $\bm{x}_t(\bm{q})$. It links the present-day cosmic web to the initial conditions at the time of recombination, when paired with Lagrangian perturbation theory. In this paper, we study the caustics of the Zel'dovich approximation \citep{Zeldovich:1970}
\begin{align}
    \bm{x}_t(\bm{q}) = \bm{q} - b_+(t) \nabla \Psi(\bm{q}) \,,
\end{align}
with the growing mode $b_+(t)$, the natural time parameter in cosmic structure formation, and the displacement potential $\Psi(\bm{q})$. The growing mode is normalised to unity at the current time, and the displacement potential is proportional to the linearly extrapolated present-day gravitational potential, modelled as a realisation of a Gaussian random field. In the Zel'dovich approximation, the density assumes the form 
\begin{align}
    \rho(\bm{x}') =
    \sum_{\bm{q} \in \bm{x}_t^{-1}(\bm{x}')} \frac{\bar{\rho}}{|1 - b_+(t)\lambda_1(\bm{q})||1-b_+(t) \lambda_2(\bm{q})||1 - b_+(t)\lambda_3(\bm{q})|}
\end{align}
linking the first shell-crossing with the condition $\lambda_1(\bm{q}) = 1/b_+(t)$ with the ordered eigenvalues $\lambda_1(\bm{q}) \geq \lambda_2(\bm{q}) \geq \lambda_3(\bm{q})$ of the Hessian of the displacement potential $\mathcal{H}\Psi(\bm{q})$, defined by $[\mathcal{H}\Psi(\bm{q})]\bm{v}_i(\bm{q}) = \lambda_i(\bm{q}) \bm{v}_i(\bm{q})$ with the associated eigenvector fields $\bm{v}_i(\bm{q})$.

\begin{figure*}
    \centering
    \includegraphics[width=\textwidth]{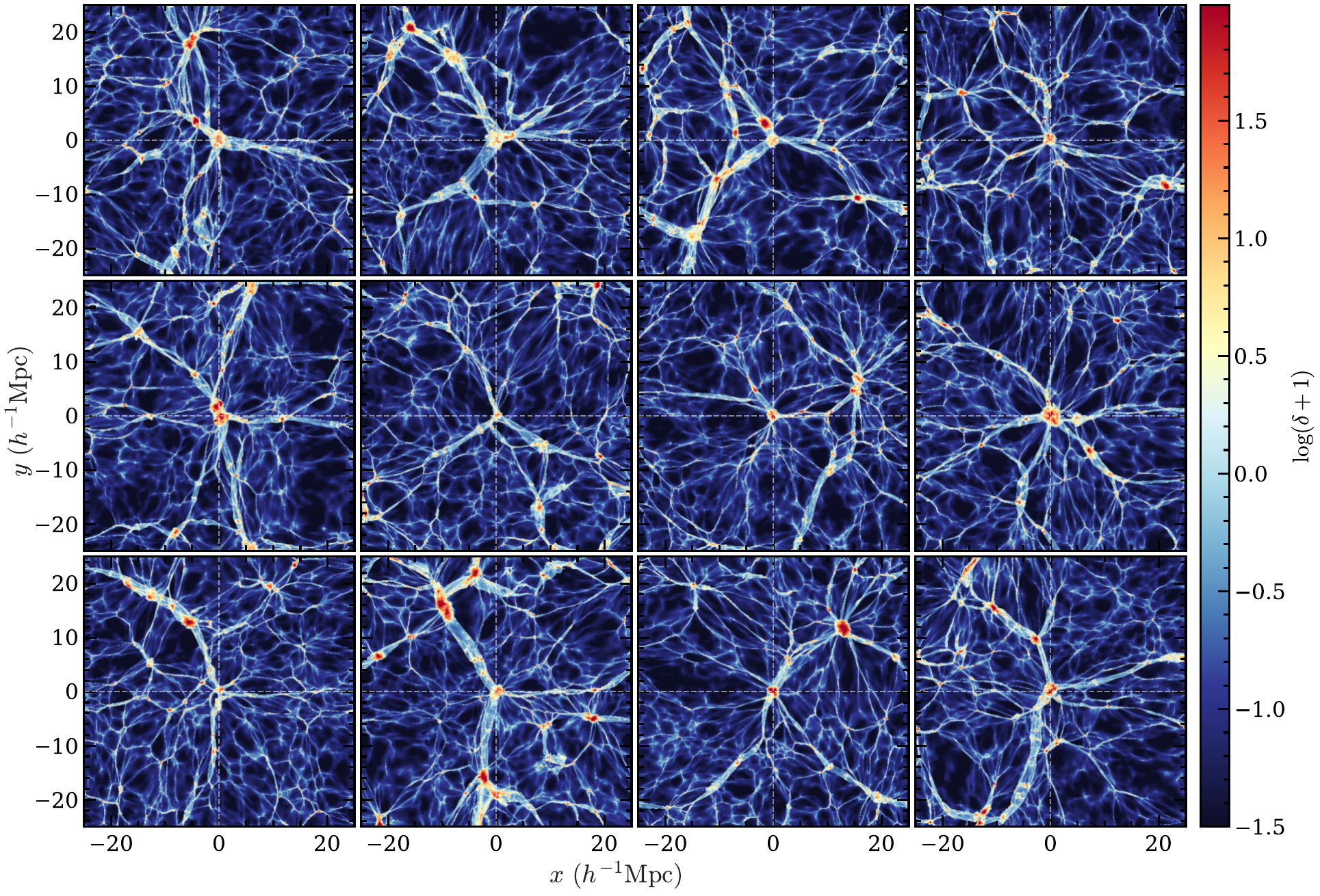}
    \caption{As in \cref{fig:random_yslice}, for a slab of thickness $10\hMpc$ along $z$, \textit{i.e.}, viewed along the filament axis.}
    \label{fig:random_zslice}
\end{figure*}

Caustic skeleton theory includes two filamentary structures, of which the umbilic filament is the most pronounced. Compared with the swallowtail filaments, the umbilic filaments are rarer, shorter, thicker and denser \citep{Feldbrugge+:2018, Hertzsch+:2026b, Read+:2026}; {see, in particular, the detailed forthcoming study by \cite{HertzschFeldbruggeWeygaert2026}.} Whereas the swallowtail forms as a fold in the wall, the umbilic filament forms at the junction of three cosmic walls, giving the cross section of the filament its characteristic tripodal morphology. When multiple filaments align, they together may form the junction of more walls. Mathematically, the proto-umbilic filaments, or D$_4$ caustics, are defined as the curves along which the first and the second eigenvalue fields coincide,
\begin{align}
    D_4 = \{ \bm{q}\,|\, \lambda_1(\bm{q}) = \lambda_2(\bm{q})\}\,,
    \label{eq:D4}
\end{align}
where we assume $\lambda_1(\bm{q})>0$.
The mass element at a point $\bm{q} \in D_4$ of the proto-umbilic filament shell-crosses in the Zel'dovich approximation at time $t_\mathrm{c}$ with $b_+(t_\mathrm{c}) = 1/\lambda_1(\bm{q})$. For convenience, we mark the shell-crossing time in terms of the growing mode $b_\mathrm{c} = b_+(t_\mathrm{c}) = 1/\lambda_1(\bm{q})$, and identify it with the formation time of the filament, when the mass element first forms a multi-stream region \citep{Feldbrugge&vandeWeygaert:2025}. Curves with $b_\mathrm{c}\leq1$ have already shell-crossed by the current time, while those with $b_\mathrm{c}>1$ will do so in the future; both are valid proto-filaments.

In this paper, we do not consider a general point on the umbilic curve, as most of the Lagrangian filament becomes tangled up in the web nodes as time progresses. We instead focus on the points on the filaments that are maximally stretched in the Zel'dovich approximation, in analogy with the filament centres in two dimensions \citep{Feldbrugge&vandeWeygaert:2025} and the wall centres in three dimensions \citep{Hertzsch+:2026a}. Assuming the filament follows its average tangent direction $\bm{v}_3$, these points satisfy the additional conditions
\begin{align}
    \bm{v}_3(\bm{q}) \cdot \nabla \lambda_3(\bm{q})=0, \quad
    \bm{v}_3(\bm{q})^T \left[\mathcal{H}\lambda_3(\bm{q})\right] \bm{v}_3(\bm{q}) > 0, \quad
    \lambda_3(\bm{q}) < 0\,,
    \label{eq:max_stretch}
\end{align}
which mark a minimum of $\lambda_3$, and hence a maximum of the stretching factor $1 - b_+(t)\lambda_3$, along $\bm{v}_3$.

\subsection{The scale-space cosmic web}
The cosmic web is characterised by its multiscale nature (see \citealt{DoroshkevichShandarinSaar1978, PressSchechter1974, Bond+1991, Bond+:1996} and numerous follow-up works): large-scale filaments are built from walls and filaments on smaller length scales, with the dark matter network branching out in a near-fractal-like pattern \citep{Einasto+2020, Einasto2025} to halo scales; see also \cite{Hertzsch+:2026a, Hertzsch+:2026b}. Numerous modern studies investigated the properties of the (simulated) scale-space cosmic web and its influence on the embedded galaxies, see, e.g., \cite{AragonCalvo+2010, Suhhonenko+2011, Jaber+2024, AragonCalvo2024}.

Cosmological redshift surveys resolve the cosmic web only above a limiting length scale, set by the survey resolution and galaxy density. To focus our analysis on representative filaments, on a given length scale $\sigma$, we consider the caustic skeleton of the cosmic web in scale space \citep{Feldbrugge&vandeWeygaert:2025, Hertzsch+:2026b}, sometimes known as hierarchical space \citep{Aragon:2010}. Explicitly, we smooth the primordial displacement potential with a Gaussian filter, 
\begin{align}
    \Psi_\sigma(\bm{q}) = \left(2\pi\sigma^2\right)^{-3/2} \int  e^{-\frac{(\bm{q} - \bm{q}')^2}{2 \sigma^2}} \Psi(\bm{q}') \mathrm{d}\bm{q}'\,.
\end{align}
By considering the proto-umbilic filaments, identified in terms of the eigenvalue fields of the smoothed displacement potential, we target our analysis to the influence on haloes of the filamentary structures on the length scale $\sigma$.

\subsection{Constrained initial conditions}
We systematically analyse the properties of haloes in the vicinity of umbilic filaments as a function of their formation time $b_\mathrm{c}$ and length scale $\sigma$ using a catalogue of constrained $N$-body simulations. We implement the caustic conditions in \cref{eq:D4,eq:max_stretch} by combining a local and a global sampling method \citep{Feldbrugge&vandeWeygaert:2023}. Given the caustic conditions, we first sample the derivatives of the displacement potential at a point with a Hamiltonian Monte Carlo sampler \citep{Hertzsch+:2026a}. These derivatives form a representative Taylor series of the potential to a given order satisfying the caustic conditions. Next, we extend this Taylor series to a Gaussian random field in space to the simulation box with the Bertschinger--Hoffman--Ribak method \citep{Bertschinger:1987, Hoffman&Ribak:1991, vandeWeygaert&Bertschinger:1996}. Finally, these initial conditions are evolved to the present day with the GADGET-4 $N$-body simulation code \citep{Springel+:2021}.

\begin{figure*}
    \includegraphics[width=2.1\columnwidth]{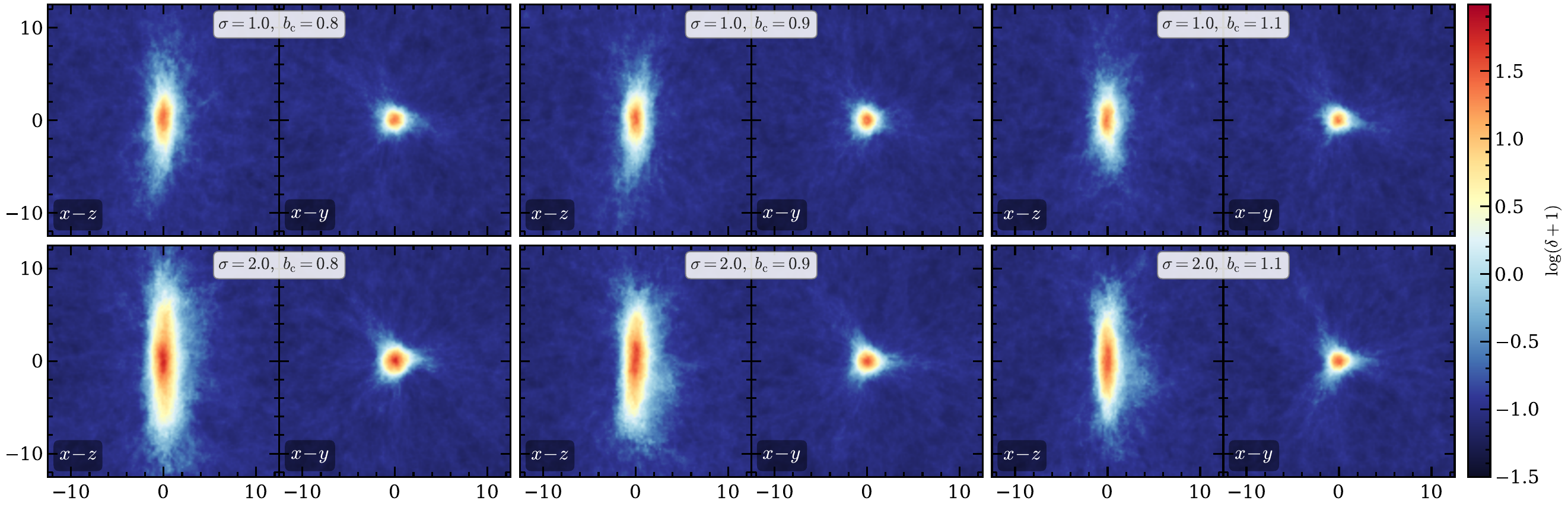}
    \caption{Median stack of the density contrast $\log(\delta+1)$ over our 99 constrained simulations, for the six combinations of filament scale $\sigma$ and collapse time $b_\mathrm{c}$. For each combination, the left panel shows the $x$--$z$ plane (a slab of thickness $10\hMpc$ along $y$) and the right panel the $x$--$y$ plane (a slab of thickness $10\hMpc$ along $z$, i.e. viewed along the filament axis). Axes are in $h^{-1}\mathrm{Mpc}$. Each simulation is recentred only on the Eulerian centre of its filament, without any rotation.}
    \label{fig:grid_stacked_den}
\end{figure*}

\paragraph*{Local sampling} Consider the local morphology of the umbilic filament by means of a Taylor expansion of the displacement potential $\Psi (\bm{q})$ around the constraint point. Using the \textit{eigenframe transformation} presented in \citet{Feldbrugge&vandeWeygaert:2023} and \citet{Hertzsch+:2026a}, we express the umbilic condition in terms of the derivatives $T_{ij\ldots k}$ of the displacement potential. The range of umbilic filament morphology is expressed by all possible Taylor expansions obeying the umbilic constraint. We here briefly review the method, which will be explained in more detail by \citet{HertzschFeldbruggeWeygaert2026}. In the eigenframe, the caustic conditions are completely expressed in terms of the second-, third- and fourth-order derivatives of the displacement potential, consisting of the terms $\bm{Y} = (T_{11}, T_{12}, \ldots, T_{3333})$. In an unconstrained Gaussian random field, these derivatives, taken in a fixed Cartesian frame, are normally distributed $\bm{Y} \sim \mathcal{N}(\bm{0}, \Sigma)$, with the PDF 
\begin{align}
    p(\bm{Y}) = \frac{\exp\left[-\frac{1}{2}\bm{Y}^T \Sigma^{-1} \bm{Y}\right]}{\sqrt{(2\pi)^n \det \Sigma}}\,.
\end{align}
Here, $n$ is the number of components of $\bm{Y}$, and the covariance matrix $\Sigma$ is determined by the power spectrum of the Gaussian random field. The rotation to the eigenframe multiplies this density by a Jacobian factor, so the derivatives in the eigenframe are no longer Gaussian \citep{Feldbrugge+:2023}. In terms of these derivatives, the caustic conditions of the umbilic filament assume the form
\begin{equation}
    \begin{split}
    \mathcal{C} = \biggl( &T_{11} = T_{22}=b_\mathrm{c}^{-1}\,,\  T_{12}=0 \,,\ T_{13}=0 \,,\ T_{23}=0 \,,\ T_{333}=0\,, \\
    & T_{33} < 0 \,,\ T_{3333} - \frac{2\left(T_{133}^2 + T_{233}^2\right)}{T_{11}-T_{33}} > 0 \biggr) \,.
    \end{split}
    \label{eq:D4_constraint}
\end{equation}
The conditions $T_{11} = T_{22}$ and $T_{12} = 0$ express the umbilic condition in \cref{eq:D4}, while $T_{333} = 0$ and the final inequality express the maximal stretching along $\bm{v}_3$ in \cref{eq:max_stretch}. The constraints leave the third-order derivatives $T_{111}, T_{112}, T_{122}$ and $T_{222}$ in the plane spanned by $\bm{v}_1$ and $\bm{v}_2$ free. Catastrophe theory shows that the umbilic filaments emerge in two forms (elliptic and hyperbolic). We here focus on the elliptic umbilic filaments and refer to the upcoming study by \cite{HertzschFeldbruggeWeygaert2026} for more details.
Schematically, we sample the statistic $\bm{Y}$ of the second- through fourth-order derivatives, $\bm{Y}=(T_{11}, \ldots T_{3333})$, subject to the umbilic constraints $\bm{c}$ with a Hamiltonian Monte Carlo sampler with the potential
\begin{equation}
    U(\bm{c}) = \frac{1}{2} \bm{Y}(\bm{c})^T \Sigma^{-1}\bm{Y}(\bm{c}) - \ln J(\bm{Y}(\bm{c})) \,,
\end{equation}
with the Jacobian associated with the eigenframe $J(\bm{Y}(\bm{c}))$, evaluated with the umbilic condition
\citep{Feldbrugge+:2023, Hertzsch+:2026a} (fully outlined in \cite{HertzschFeldbruggeWeygaert2026}). This calculation results in a set of samples $\{\bm{c}_i\}$, each corresponding to a Taylor series encoding a local representation of a proto-umbilic filament.

Having sampled a constraint realisation $\bm{c}_i$, we then rotate the derivatives $T_{ij\ldots k}$ according to \cite{Hertzsch+:2026a, HertzschFeldbruggeWeygaert2026} to orientate the filament and emanating walls with the coordinate axes.

\paragraph*{Global sampling} Given an umbilic filament constraint realisation $\bm{c}_i$, we extend it as a Gaussian random field $\Psi$ to the simulation box with the Bertschinger--Hoffman--Ribak method \citep{Bertschinger:1987, Hoffman&Ribak:1991, vandeWeygaert&Bertschinger:1996}. We first construct the mean field obeying the derivatives $\bm{c}$. Next, we sample the residual field accounting for the random nature of the displacement potential. In doing so, we extend the condition giving rise to the proto-umbilic filament to the simulation box, and weave the emerging filament into a random realisation of the global large-scale structure.

The randomness of the initial conditions is therefore twofold. First, we randomly draw a local realisation of the umbilic filament. Second, we use an unconstrained Gaussian random field to extend this umbilic filament to the simulation box.

\section{Filament formation and halo population}
\label{sec:filament_pop}

In this section we describe the setup on which the rest of the analysis builds: the $N$-body simulations, the dark matter filaments that form at the centre of each one, and the population of haloes that forms in and around them.

\subsection{$N$-body simulations}
\label{sec:nbody}
We run dark matter-only $N$-body simulations with the GADGET-4 code \citep{Springel+:2021}, assuming a flat $\Lambda$CDM cosmology with $\Omega_\mathrm{m}=0.308$, $\Omega_\Lambda=0.692$, $\Omega_\mathrm{b}=0.0482$ and $h=0.678$. Each simulation follows $256^3$ particles in a periodic box of side $50\hMpc$, which corresponds to a particle mass of $6.4\times10^{8}\hMsun$, with a comoving gravitational softening length of $10\hkpc$. For each realisation, we first generate unconstrained initial conditions at $z=63$ with the generator of GADGET-4, using the analytic linear power spectrum of \citet{Efstathiou+:1992} with shape parameter $\Gamma=0.21$, spectral index $n_\mathrm{s}=1$ and normalisation $\sigma_8=0.9$. 
We then pass the initial snapshot through the pipeline that implements the method described in \cref{sec:methods}: it computes the displacement potential from the particle distribution, imposes the constraints of the filament on it, and uses the modified potential to redefine the positions and velocities of the particles, preserving the initial power spectrum. The modified snapshot is then used as the initial conditions of a new GADGET-4 run, which we evolve to $z=0$.

We run 99 realisations, each defined by the random seed of its unconstrained initial conditions, for each of the six combinations of filament scale, $\sigma=1.0\hMpc$ and $2.0\hMpc$, and collapse time, $b_\mathrm{c}=0.8$, $0.9$ and $1.1$, for a total of 594 simulations. The six combinations of a given realisation are built from the same unconstrained initial conditions, so that the large-scale structure that surrounds the filament is the same and only the imposed filament changes. In each simulation, the filament is imposed at the centre of the box, with its axis along the $z$ direction and one of its walls in the $x$--$z$ plane extending towards $+x$. We save snapshots at $z=63$, which contain the modified initial conditions, and at $z=0$.

{We note that $b_\mathrm{c}$ is the shell-crossing time of the displacement potential smoothed on the scale $\sigma$ in the Zel'dovich approximation (\cref{sec:methods}). Filaments with $b_\mathrm{c}\leq1$ are therefore expected to have collapsed on that scale by $z=0$, and those with $b_\mathrm{c}=1.1$ to do so afterwards. This does not preclude the presence of a filament at $z=0$ in the latter case, since the structure on smaller scales, which the smoothing removes, collapses earlier.}

\begin{figure*}
    \includegraphics[width=1.78\columnwidth]{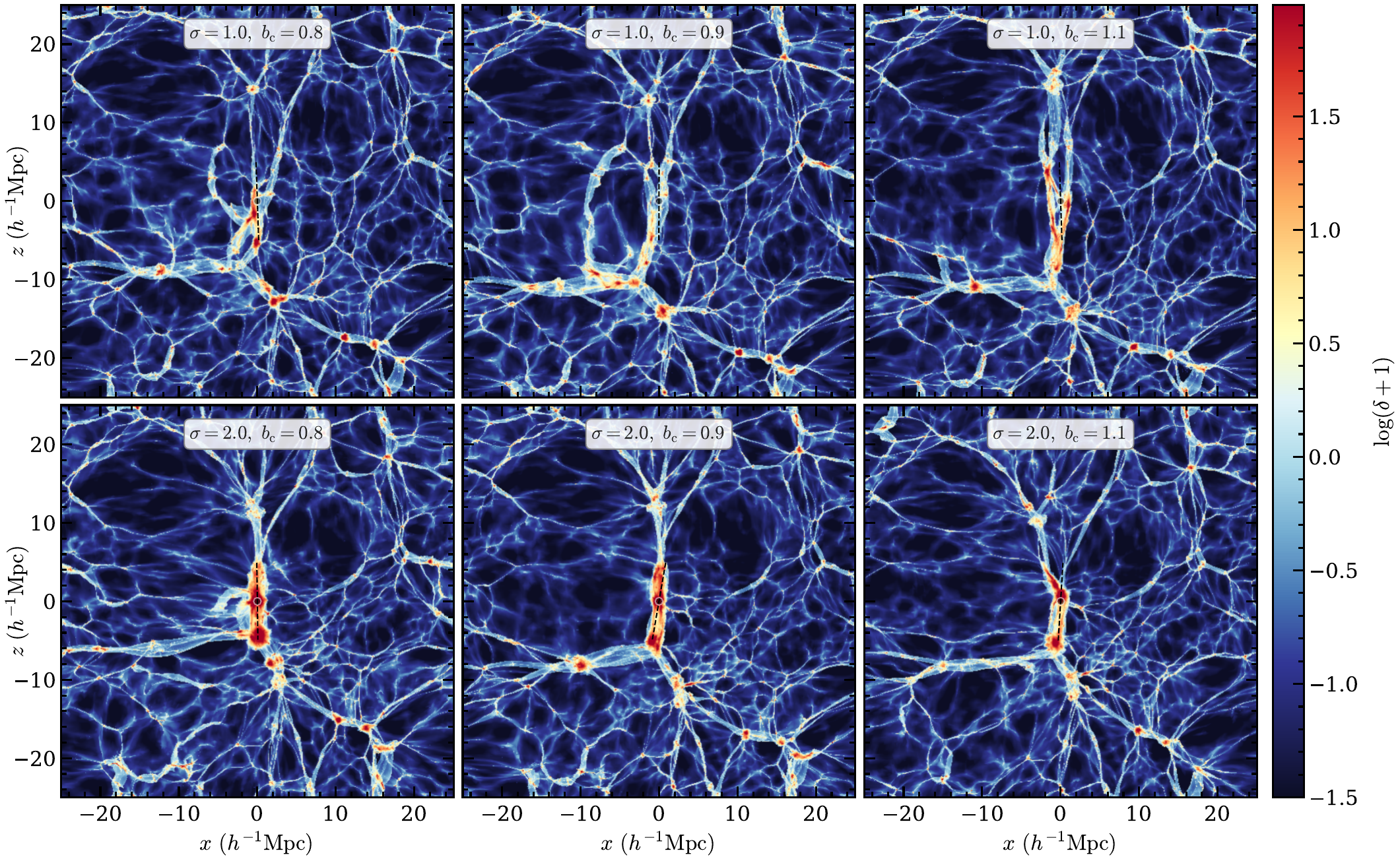}\\[0.5em]
    \includegraphics[width=1.75\columnwidth]{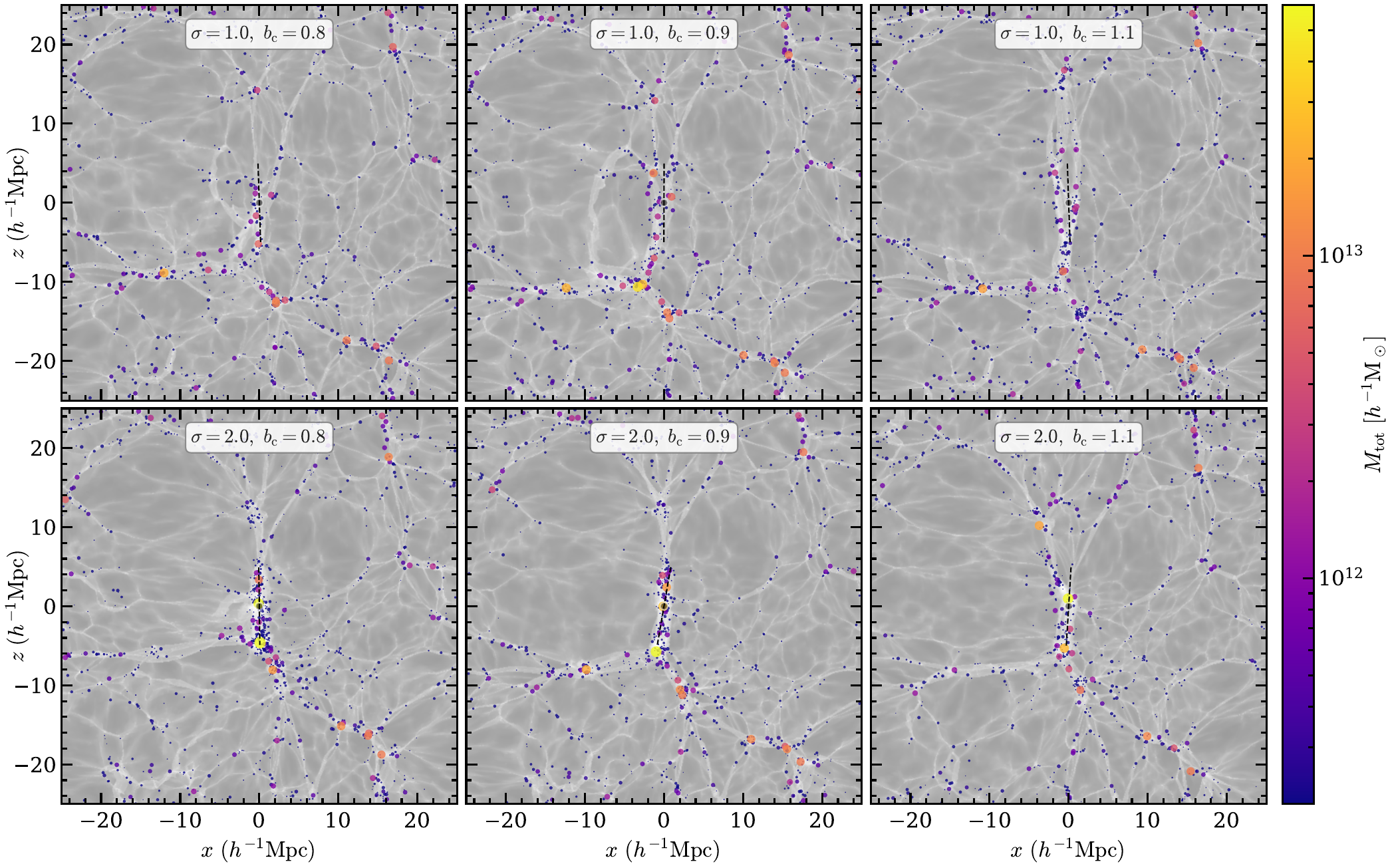}
    \caption{Projected density and halo distribution around the central filament in one of our constrained simulations, for the six combinations of filament scale $\sigma$ and collapse time $b_\mathrm{c}$. Each panel shows a slab of thickness $10\hMpc$ along $y$, centred on the Eulerian centre of the filament; the dashed segment marks its Eulerian axis. \textit{Top:} density contrast $\log(\delta+1)$. \textit{Bottom:} haloes over the same density field (grey scale), coloured and sized by total mass $M_\mathrm{tot}$.}
    \label{fig:grid_xyslice}
\end{figure*}

\subsection{Dark matter filaments}
\label{sec:dm_filaments}

We start with the dark matter field, to show the kind of filaments produced by the imposed constraints, how much they vary between realisations and, through the stacks, what the average effect of $\sigma$ and $b_\mathrm{c}$ is.

\begin{figure*}
    \includegraphics[width=1.75\columnwidth]{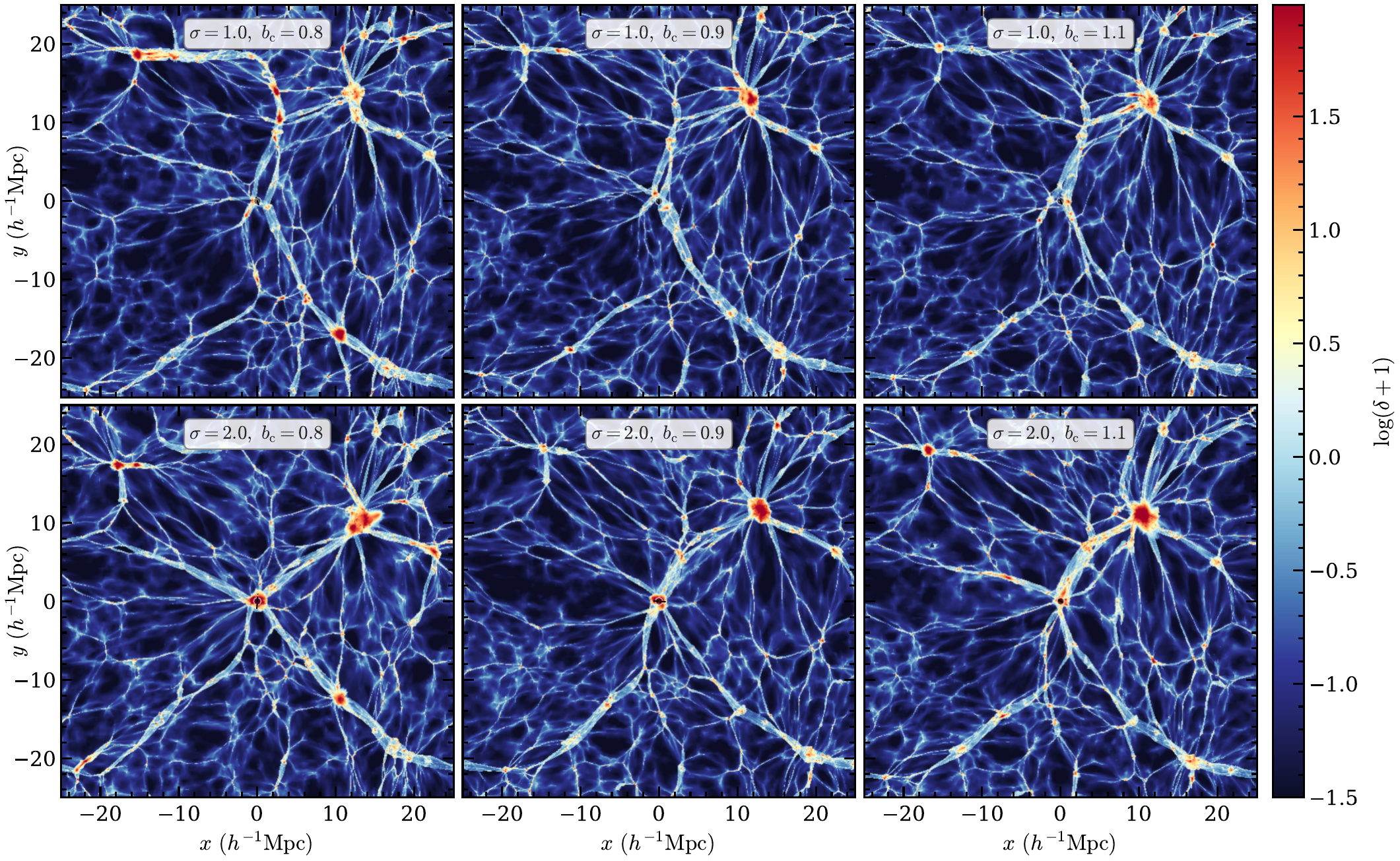}\\[0.5em]
    \includegraphics[width=1.75\columnwidth]{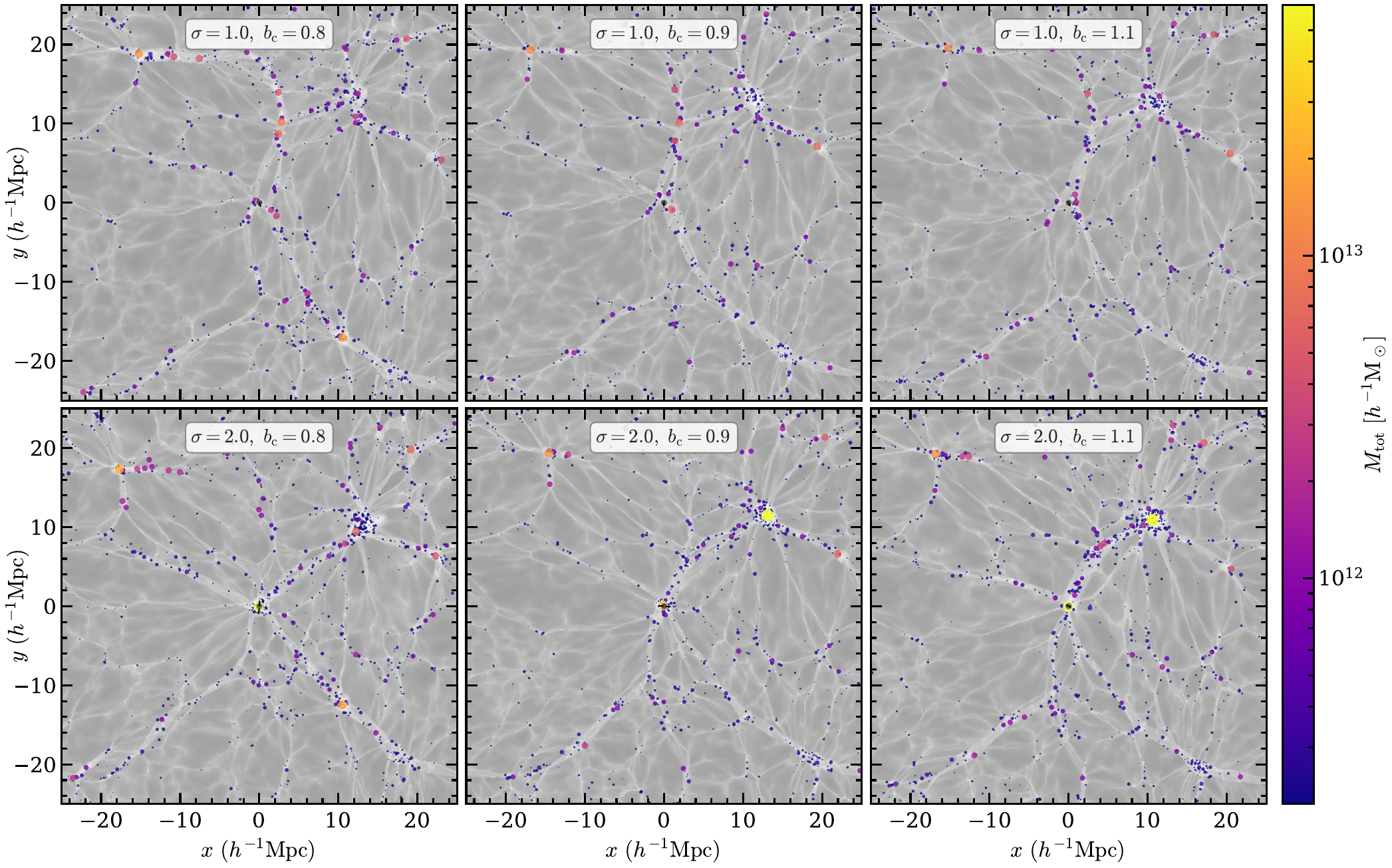}
    \caption{As in \cref{fig:grid_xyslice}, for a slab of thickness $10\hMpc$ along $z$, \textit{i.e.}, viewed along the filament axis. The dashed segment is now the projection of that axis onto the $x$--$y$ plane.}
    \label{fig:grid_zslice}
\end{figure*}

\Cref{fig:random_yslice,fig:random_zslice} show the dark matter density field at $z=0$ for 12 randomly selected realisations with $\sigma=2.0\hMpc$ and $b_\mathrm{c}=0.9$, in slabs of thickness $10\hMpc$ along the $y$ and $z$ axes, respectively. Each panel corresponds to a different filament (\textit{i.e.}, different initial constraints on the tidal field) and a different surrounding structure (\textit{i.e.}, a different seed in the GADGET initial conditions). In the edge-on projection (\cref{fig:random_yslice}), a filamentary structure forms at the centre of the box in most realisations, elongated preferentially along the $z$ axis, which is the direction imposed through the constraints, and with dense knots along its length. The surrounding environment affects the Eulerian evolution of the filament: in some realisations it appears bent with respect to the $z$ axis, and in others it connects to neighbouring filaments and nodes. In some panels a broad, diffuse structure adjacent to the filament is also visible, which corresponds to a wall. When viewed along the $z$ axis (\cref{fig:random_zslice}), the filament appears as a central overdensity from which typically three branches emerge, although in some realisations there are more or fewer. These branches are walls seen edge-on, and three walls converging at the filament is the configuration expected for the elliptic umbilic $D_4$ caustic of the caustic skeleton formalism \citep{Feldbrugge+:2018, Hertzsch+:2026a}. 

{To locate the filament in each simulation at $z=0$, we select the particles that in the initial conditions lie within $3\hMpc$ of the centre of the box, where the constraints are imposed, and follow them to $z=0$. The centre of mass of this set defines the centre of the Eulerian filament, its direction of largest elongation, given by the eigenvectors of its inertia tensor, defines the Eulerian axis, and the velocity of its centre of mass defines the rest frame of the filament. The perpendicular distance \DE\ of a halo is its shortest distance to this axis.}

\Cref{fig:grid_stacked_den} shows the median stack of the density field around the filament over the 99 simulations, for the six combinations of $\sigma$ and $b_\mathrm{c}$. For each combination, the left panel shows the $x$--$z$ plane (a slab along $y$, i.e. an edge-on view of the filament) and the right panel the $x$--$y$ plane (a slab along $z$, i.e. viewed along the filament axis). Each simulation is recentred on the Eulerian centre of its filament but not rotated, so each stack averages over filaments whose Eulerian axes are not exactly aligned with $z$, and over different surrounding environments. Despite this, in all cases the stack reveals an average filament elongated along the $z$ axis, confirming it as the preferential orientation of the structure. The properties of this average filament depend on the parameters: it is longer and wider for $\sigma=2.0\hMpc$ than for $\sigma=1.0\hMpc$, and it is slightly more extended for lower $b_\mathrm{c}$, particularly for $\sigma=2.0\hMpc$. Viewed along the filament axis, the stacks show a compact, dense core surrounded by a faint triangular structure. In individual realisations the filament is a central overdensity from which typically three walls emerge (\cref{fig:random_zslice}), so the triangular shape of the stacks arises from averaging this configuration around a roughly round filament. Owing to the orientation of the initial constraints, one of these walls lies on the $x$--$z$ plane, extending towards positive $x$, which appears as a faint extension to the right of the filament in the $x$--$z$ panels and as a tail in the $x$--$y$ panels. Since this orientation is set by the constraints imposed on the initial conditions, it is progressively lost when the filament is required to collapse earlier: the triangular shape and the extension are more clearly visible for $\sigma=2.0\hMpc$ than for $\sigma=1.0\hMpc$, and, for a given $\sigma$, for $b_\mathrm{c}=1.1$ than for lower $b_\mathrm{c}$. 
Thus, while the core of the average filament is more extended for lower $b_\mathrm{c}$, its triangular morphology is more marked for filaments that have not yet collapsed {on the scale $\sigma$ by $z=0$. This does not mean that there is no filament in those cases: in the panels with $b_\mathrm{c}=1.1$ the structure on the scale $\sigma$ is still collapsing, but the smaller scales have already collapsed and build the filamentary overdensity seen at the centre, in the region where the larger-scale filament is forming (\cref{sec:nbody}).}

\subsection{Halo population}
\label{sec:halo_pop}

Haloes are identified with a friends-of-friends algorithm \citep{Davis+:1985} with a linking length of $b=0.2$ times the mean interparticle separation, and their mass is the sum of the masses of their member particles. We only consider haloes with at least 300 dark matter particles, so we adopt $10^{11.3}\hMsun$ as the lower limit of our first mass bin, which lies slightly above that threshold. The goal of this work is to characterise how the properties of haloes depend on their position with respect to the filament, which we quantify through the perpendicular distance \DE\ measured at $z=0$. Since the response of a halo to its environment is expected to depend strongly on its mass, we study all properties in three mass bins, $11.3\le\log_{10}(M/h^{-1}\mathrm{M}_\odot)<12.0$, $12.0\le\log_{10}(M/h^{-1}\mathrm{M}_\odot)<13.0$ and $13.0\le\log_{10}(M/h^{-1}\mathrm{M}_\odot)<15.1$, which we refer to as low-, intermediate- and high-mass haloes, the latter also being the most massive ones. The bins separate haloes below $\sim10^{12}\hMsun$, whose spins are reported to be preferentially parallel to filaments, from those above $\sim10^{13}\hMsun$, whose spins tend to be perpendicular to them, with the intermediate bin covering the transition between both regimes (the so-called spin flip). In this section we describe the halo population of our simulations: its mass distribution, which sets the mass range available to each bin, and its spatial distribution around the filament.

{We measure the following properties of each halo. Its position and velocity are those of the centre of mass of its member particles, and the velocity is expressed in the rest frame of the filament. The spin parameter is that of \citet{Bullock+:2001}, $\lambda=J/(\sqrt{2}\,M_{200}V_{200}R_{200})$, where $M_{200}$ and $R_{200}$ are the mass and radius that enclose 200 times the critical density, $V_{200}^2=GM_{200}/R_{200}$ and $J$ is the angular momentum of the halo about its centre of mass. The shape is characterised by the shape tensor of the friends-of-friends particles, computed with respect to their centre of mass, with neither reduced weights nor iterations; $\aE$ is the eigenvector of its largest eigenvalue, and $c/a$ is the square root of the ratio between its smallest and largest eigenvalues. To compare with the initial conditions, we follow the member particles of each halo back to $z=63$, where they define its Lagrangian patch, and $\JL$ is the direction of the angular momentum of this patch about its centre of mass.}

\begin{figure}
    \includegraphics[width=\columnwidth]{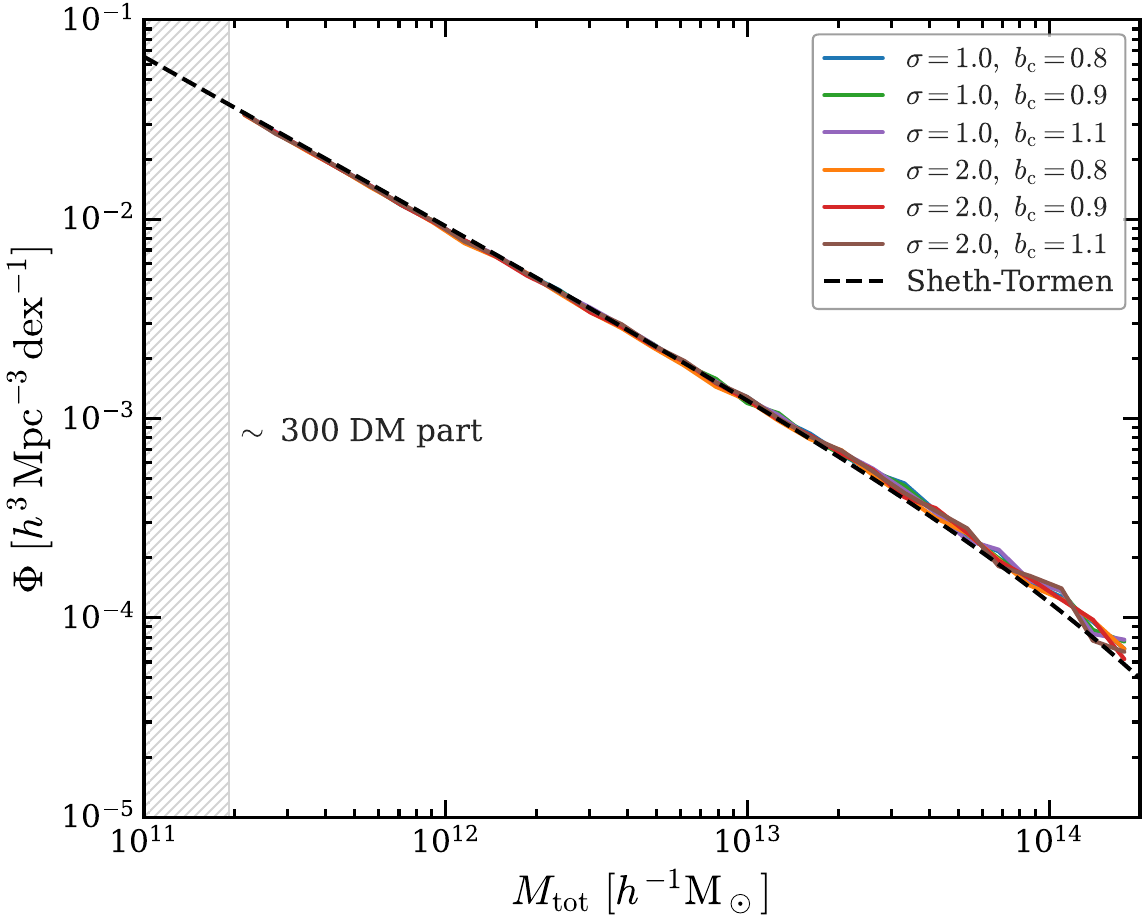}\\[0.5em]
    \caption{Differential halo mass function, $\Phi \equiv \mathrm{d}n/\mathrm{d}\log_{10}M$, obtained by stacking the halo catalogues of our 99 constrained simulations into a single effective volume. Each colour corresponds to one combination of filament scale $\sigma$ and collapse time $b_\mathrm{c}$. The hatched region marks masses below 300 dark matter particles. The black dashed line is the \citet{Sheth&Tormen:1999} prediction for the same cosmology.}
    \label{fig:mass_function}
\end{figure}

\begin{figure*}
    \includegraphics[width=1.85\columnwidth]{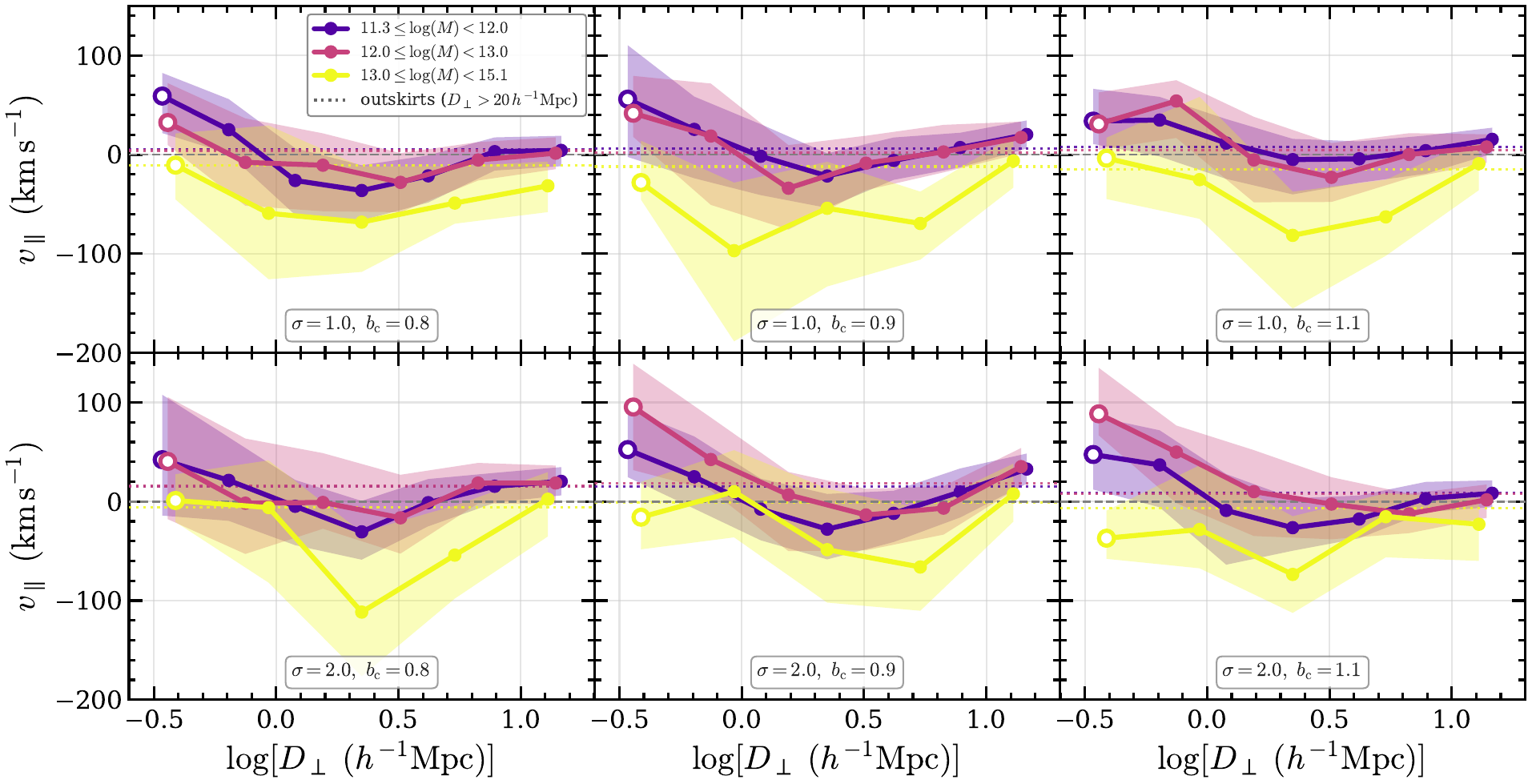}
    \caption{Component of the halo peculiar velocity parallel to the filament axis, $v_\parallel$, as a function of the perpendicular distance to the filament, \DE. Negative values indicate motion towards the centre of the filament; positive values indicate motion away from it. Rows correspond to filament scale $\sigma$ and columns to collapse time $b_\mathrm{c}$. Coloured lines show the results for three halo mass bins, with shaded bands giving the 95 per cent confidence interval from a block bootstrap over the 99 simulations. Dotted lines show the same statistic for haloes in the outskirts of each simulation. The dashed line marks $v_\parallel=0$. The open symbol marks the innermost \DE\ bin, which collects all haloes below the first bin edge.}
    \label{fig:vpar_vs_DE}
\end{figure*}

As an example, \cref{fig:grid_xyslice,fig:grid_zslice} show the density field and the halo distribution around the central filament in one of our simulations, for the six combinations of $\sigma$ (rows) and $b_\mathrm{c}$ (columns), in slabs of thickness $10\hMpc$ along the $y$ and $z$ axes, respectively, centred on the Eulerian centre of the filament. In each figure, the top panels show the density contrast, $\log(\delta+1)$, while the bottom panels show the haloes of the simulation over the same density field, now in grey scale. Haloes are represented by points whose colour and size increase with their total mass, so the most massive haloes appear as the largest and brightest symbols. The dashed segment marks the Eulerian axis of the filament, or its projection onto the $x$--$y$ plane in the case of the $z$ slab. As the six panels share the same initial random field (\cref{sec:nbody}), the large-scale structure that surrounds the filament is the same in all of them and only the imposed filament changes.

In all panels, haloes trace the cosmic web: low-mass haloes are distributed along the filaments, forming chains, and are rare in underdense regions, while the most massive haloes are preferentially located at nodes and filament junctions. At the position of the imposed filament, the halo population in this realisation depends on $\sigma$. For $\sigma=1.0\hMpc$, the filament is thin and has low contrast with respect to the surrounding filaments, and it hosts few haloes, with fewer massive ones than the $\sigma=2.0\hMpc$ filament. For $\sigma=2.0\hMpc$, in contrast, the filament is the dominant structure at the centre of the box and is more richly populated, with some of the most massive haloes of the simulation located on the filament axis, at its centre and near one of its ends (\cref{fig:grid_xyslice}). Viewed along the filament axis (\cref{fig:grid_zslice}), the filament appears as a bright node from which several structures emerge, which is more prominent for $\sigma=2.0\hMpc$, where the central halo is also massive. The differences with $b_\mathrm{c}$ are more subtle: for $\sigma=2.0\hMpc$ the filament is slightly thicker and denser for $b_\mathrm{c}=0.8$ than for $b_\mathrm{c}=1.1$.

The corresponding halo mass functions are presented in \Cref{fig:mass_function}. They are obtained by stacking the halo catalogues of the 99 simulations of each combination of $\sigma$ and $b_\mathrm{c}$, together with the prediction of \citet{Sheth&Tormen:1999} computed for the cosmology and the initial power spectrum of our simulations. The six mass functions are nearly indistinguishable, except for small differences at the high-mass end, where the number of haloes is small, so the filament parameters do not change the overall halo abundance. They follow the Sheth--Tormen prediction closely over most of the mass range, and lie slightly above it for $M\gtrsim5\times10^{13}\hMsun$. This small excess is consistent with our sampling: every simulation has a filament imposed at its centre (\cref{sec:nbody}), so the stacked sample is expected to be somewhat biased towards massive haloes with respect to randomly selected volumes of the same size. Since this bias is shared by all simulations, comparisons between them remain fair. The hatched region marks the limit of 300 dark matter particles, which sets the lower mass cut adopted in this work.

\section{Infall kinematics}
\label{sec:infall_kinematics}

We start the analysis of the haloes with their motion relative to the filament. We study the components of the halo peculiar velocity parallel and perpendicular to the filament axis, which tell us whether and where haloes fall onto the filament, and we then compare the perpendicular motion with the Hubble flow to identify the region that has decoupled from the cosmic expansion.

\begin{figure*}
    \includegraphics[width=1.85\columnwidth]{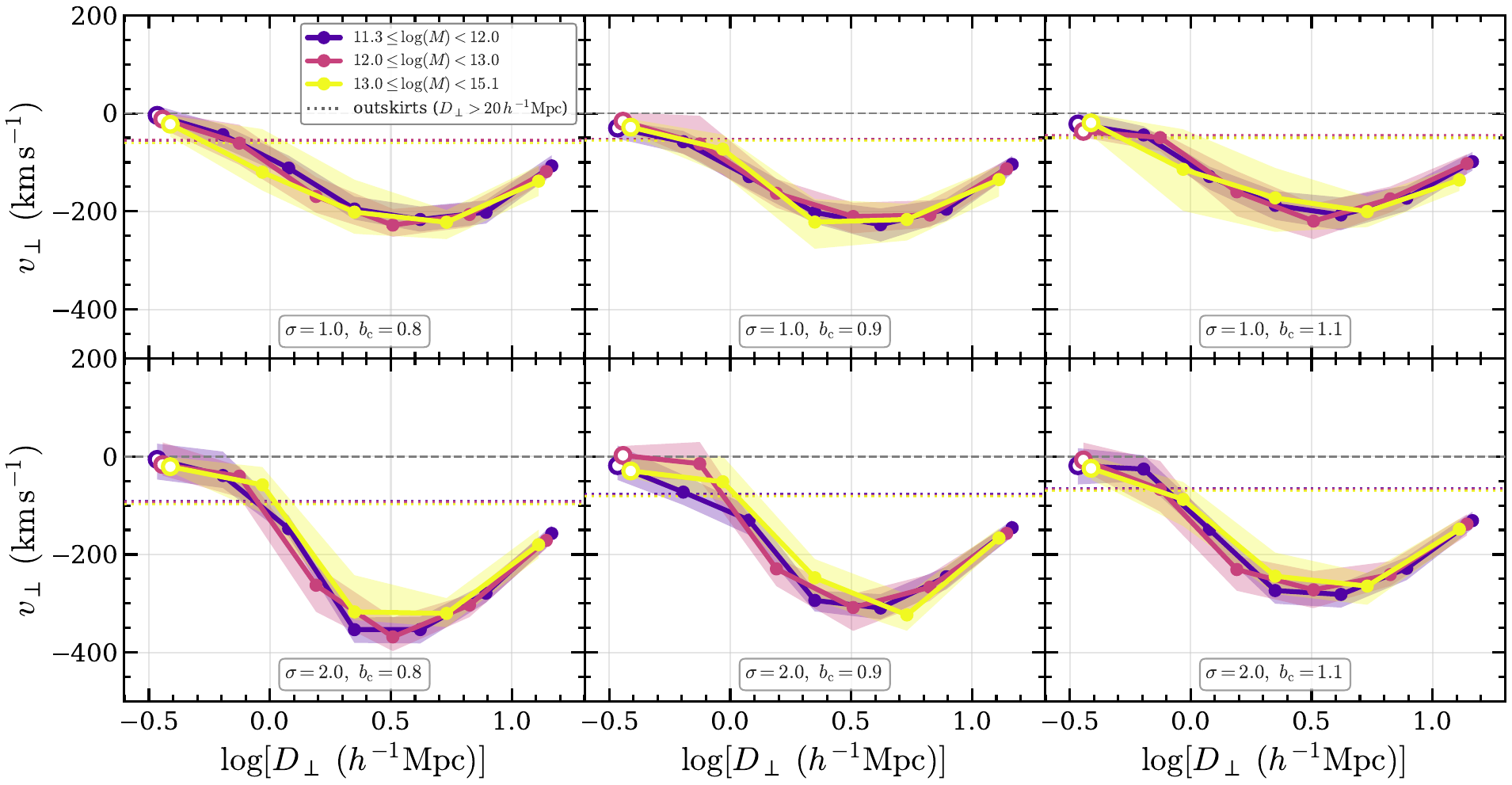}
    \caption{Component of the halo peculiar velocity perpendicular to the filament axis, $v_\perp$, as a function of \DE. Negative values indicate infall towards the filament axis; positive values indicate motion away from it. Rows correspond to filament scale $\sigma$ and columns to collapse time $b_\mathrm{c}$. Coloured lines show the results for three halo mass bins, with shaded bands giving the 95 per cent confidence interval from a block bootstrap over the 99 simulations. Dotted lines show the same statistic for haloes in the outskirts of each simulation. The dashed line marks $v_\perp=0$. The open symbol marks the innermost \DE\ bin, which collects all haloes below the first bin edge.}
    \label{fig:vperp_vs_DE}
\end{figure*}

\begin{figure*}
    \includegraphics[width=1.9\columnwidth]{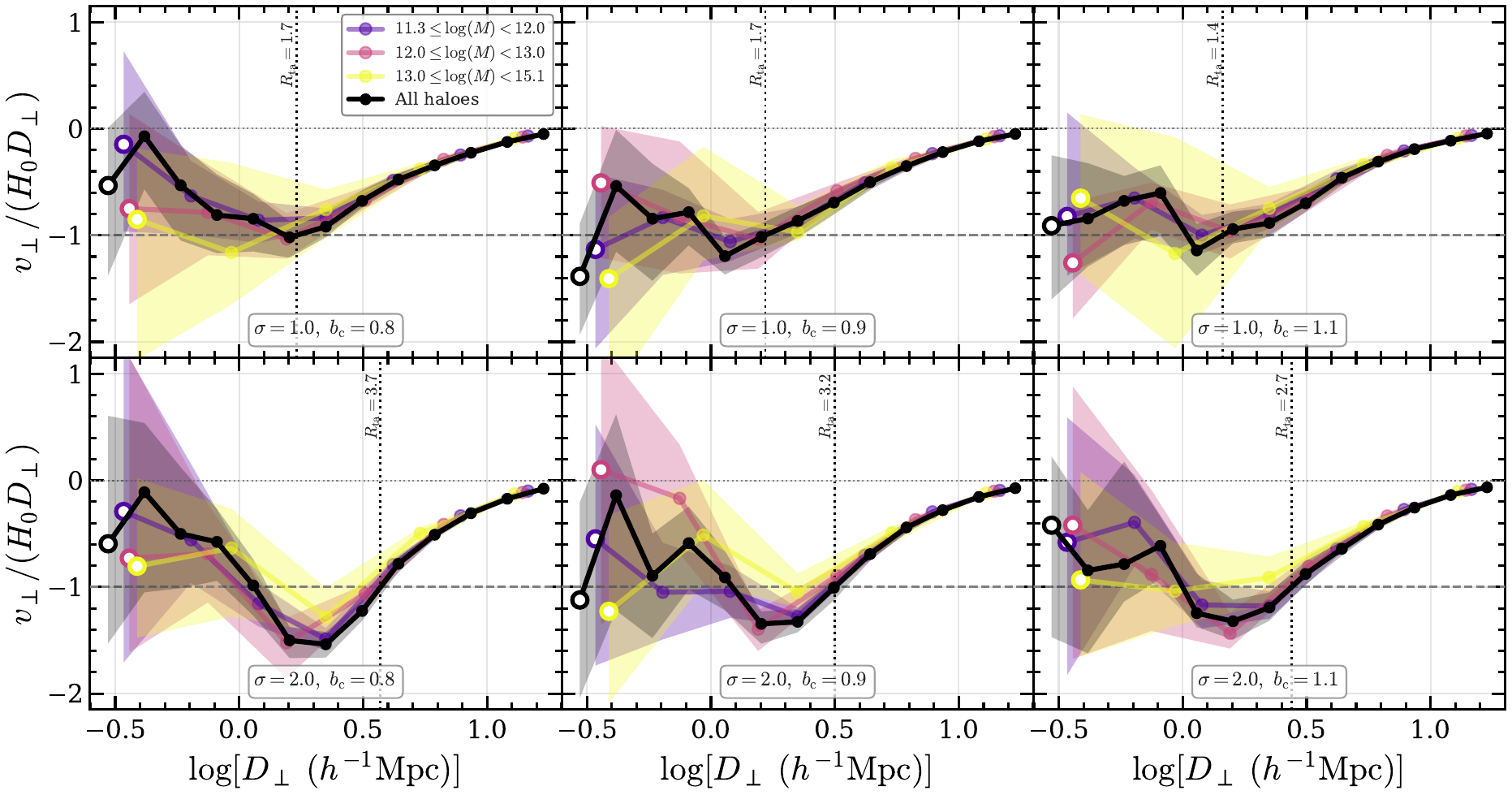}
    \caption{Component of the halo peculiar velocity perpendicular to the filament axis, normalised by the local Hubble flow velocity, $v_\perp/(H_0 \DE)$, as a function of \DE. Rows correspond to filament scale $\sigma$ and columns to collapse time $b_\mathrm{c}$. Coloured lines show the results for three halo mass bins and the black line shows the result for all haloes, with shaded bands giving the 95 per cent confidence interval from a block bootstrap over the 99 simulations. The dotted horizontal line marks $0$ and the dashed horizontal line marks $-1$. The vertical dotted line marks the turnaround radius $R_{\rm ta}$, where the curve for all haloes crosses $-1$. The open symbols mark the innermost \DE\ bin, which collects all haloes below the first bin edge.}
    \label{fig:vperp_hubble_vs_DE}
\end{figure*}

\Cref{fig:vpar_vs_DE} shows the component of the halo peculiar velocity parallel to the filament axis, $v_\parallel$, as a function of the perpendicular distance to the filament, \DE. Velocities are measured in the rest frame of the filament, and negative values indicate motion along the axis towards the centre of the filament, while positive values indicate motion away from it. Each panel corresponds to one combination of filament scale $\sigma$ (rows) and collapse time $b_\mathrm{c}$ (columns). Solid lines show the median $v_\parallel$ of haloes in three mass bins, and shaded bands give the corresponding 95 per cent confidence intervals from a block bootstrap over the 99 simulations. Dotted lines show the median for haloes in the outskirts of each simulation ($\DE>20\hMpc$), which represents the behaviour expected far from the filament, and the dashed line marks $v_\parallel=0$. The open symbol corresponds to the innermost \DE\ bin, which collects all haloes below the first bin edge.

All haloes, regardless of their mass, show a similar behaviour as a function of \DE: $v_\parallel$ reaches a minimum at a distance of $\sim1$--$3\hMpc$ from the filament axis, comparable to the scale of the filaments, and increases towards the axis. {At these distances the median $v_\parallel$ is negative in all mass bins, so haloes typically fall towards the centre of the filament along its axis. This infall is clear for the most massive haloes, whose velocities remain negative over most of the range of distances. For low- and intermediate-mass haloes the bands include $v_\parallel=0$ in most panels, so the infall is less significant and also consistent with random motions along this direction.} The behaviour closer to the axis depends on mass. {In the innermost bin, low- and intermediate-mass haloes cross zero and reach positive velocities, \textit{i.e.}, they move away from the centre of the filament, with bands that exclude $v_\parallel=0$ in most panels or lie very close to doing so. This is more pronounced for $\sigma=2.0\hMpc$, particularly for the intermediate-mass bin with $b_\mathrm{c}=0.9$ and $1.1$. The most massive haloes, in contrast, show no significant trend in either direction.} At large \DE\ all curves tend towards the dotted lines, which are close to zero, so motions along the axis become small far from the filament. {Beyond the stronger motion away from the centre for $\sigma=2.0\hMpc$ mentioned above, we find no clear systematic dependence of the overall trends on $\sigma$ or $b_\mathrm{c}$.}

\Cref{fig:vperp_vs_DE} shows the component of the halo peculiar velocity perpendicular to the filament axis, $v_\perp$, as a function of the perpendicular distance to the filament, \DE. Negative values indicate motion towards the filament axis (infall), and positive values motion away from it. The layout is the same as in \cref{fig:vpar_vs_DE}: each panel corresponds to one combination of $\sigma$ (rows) and $b_\mathrm{c}$ (columns), solid lines show the median $v_\perp$ of haloes in three mass bins with their 95 per cent bootstrap confidence intervals, dotted lines show the median for haloes in the outskirts of each simulation ($\DE>20\hMpc$), the dashed line marks $v_\perp=0$, and the open symbol corresponds to the innermost \DE\ bin.

In all panels $v_\perp$ is negative over the whole range of distances, so haloes at all distances typically fall towards the filament axis. The profiles have a characteristic U shape: $v_\perp$ is close to zero in the innermost bin, becomes progressively more negative with increasing \DE\ until it reaches a minimum at $\sim3$--$5\hMpc$, and then increases again towards larger distances. In contrast to $v_\parallel$, we find no dependence of this behaviour on halo mass: the three mass bins follow the same profile within the uncertainties. The profiles do depend on the filament parameters. The infall velocity at the minimum is larger for $\sigma=2.0\hMpc$ than for $\sigma=1.0\hMpc$, and for $\sigma=2.0\hMpc$ it also increases with decreasing $b_\mathrm{c}$, \textit{i.e.}, it is larger for filaments that collapse earlier. For $\sigma=1.0\hMpc$ the dependence on $b_\mathrm{c}$ is weak. The dotted lines are not zero: even in the outskirts of the simulations, at $\DE>20\hMpc$, haloes have a net infall velocity towards the filament axis, which is larger for $\sigma=2.0\hMpc$ than for $\sigma=1.0\hMpc$. This indicates that, in a box of $50\hMpc$, we are still not far enough from the filament for the dynamics of the haloes to be independent of its presence. Consistently, the curves approach the dotted lines at large \DE, but remain more negative at the largest distances shown.

\begin{figure*}
    \includegraphics[width=1.9\columnwidth]{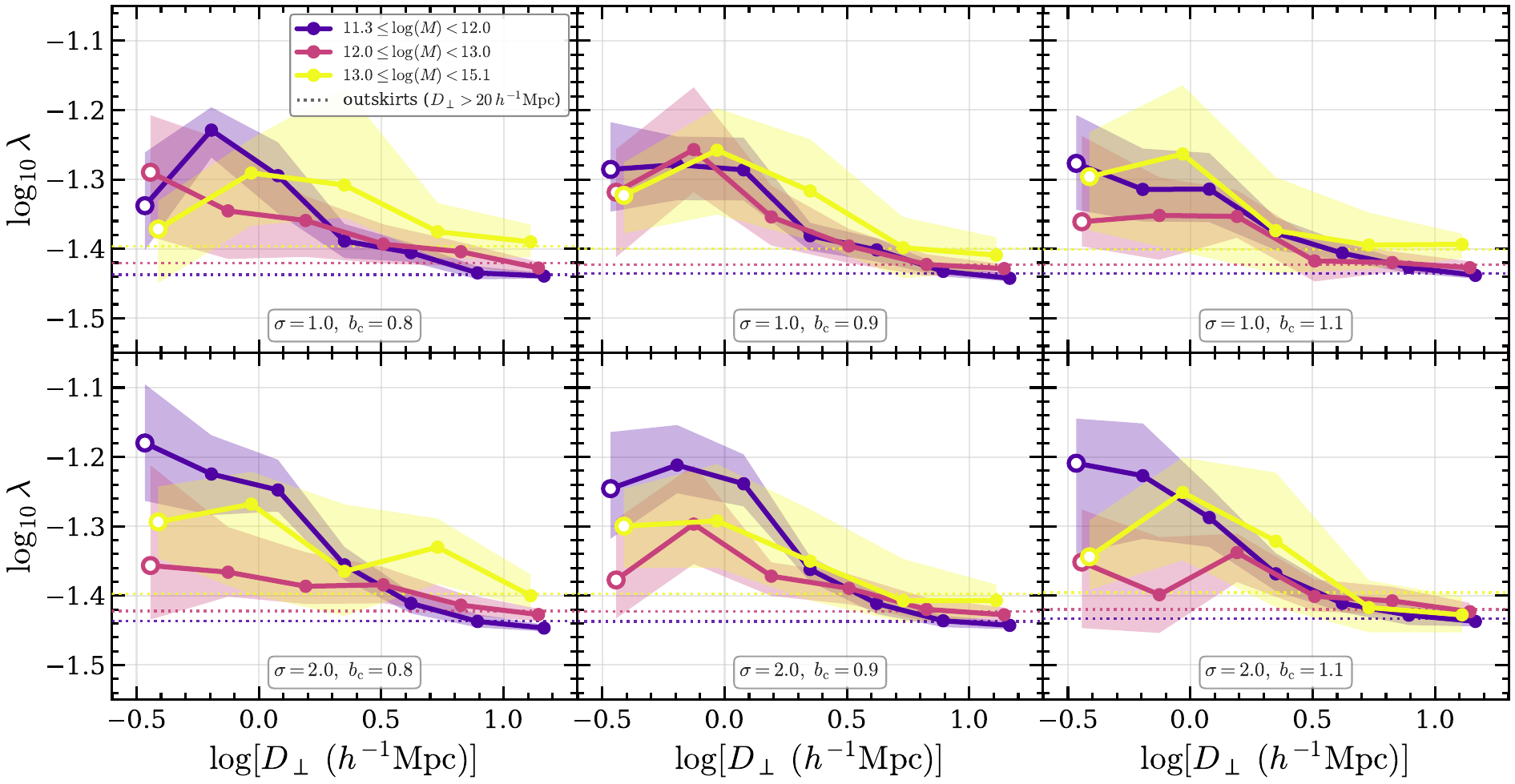}
    \caption{Halo spin parameter, $\log_{10}\lambda$, as a function of the perpendicular distance to the filament, \DE. Rows correspond to filament scale $\sigma$ and columns to collapse time $b_\mathrm{c}$. Coloured lines show the results for three halo mass bins, with shaded bands giving the 95 per cent confidence interval from a block bootstrap over the 99 simulations. Dotted lines show the same statistic for haloes in the outskirts of each simulation. The open symbol marks the innermost \DE\ bin, which collects all haloes below the first bin edge.}
    \label{fig:loglambda_vs_DE}
\end{figure*}

The peculiar velocity $v_\perp$ shown in \cref{fig:vperp_vs_DE} is measured with respect to the Hubble flow, so $v_\perp=0$ corresponds to a halo that simply follows the cosmic expansion, and not to a halo at rest with respect to the filament. Negative values of $v_\perp$ therefore indicate that haloes move towards the filament faster than the expansion carries them away, but they do not by themselves tell us whether haloes are actually collapsing onto the filament or are still receding from it at a reduced rate. To address this question we compare $v_\perp$ with the Hubble flow velocity at the perpendicular distance of each halo, $H_0\DE$, where $H_0=100\,h\,\mathrm{km\,s^{-1}\,Mpc^{-1}}$, and show in \cref{fig:vperp_hubble_vs_DE} the ratio $v_\perp/(H_0\DE)$. With this normalisation, $v_\perp/(H_0\DE)=0$ corresponds to pure Hubble flow, values between $0$ and $-1$ to haloes that are still expanding away from the filament but more slowly than the Hubble flow, and $v_\perp/(H_0\DE)=-1$ to haloes with zero total velocity with respect to the filament, \textit{i.e.}, at turnaround. Values below $-1$ correspond to haloes that are falling towards the filament in physical terms. The distance at which the profile crosses $-1$ defines the turnaround radius, $R_{\rm ta}$, which separates the region still dominated by the expansion from the region that has decoupled from it and collapses onto the filament.

Since $v_\perp$ shows no dependence on halo mass (\cref{fig:vperp_vs_DE}), in \cref{fig:vperp_hubble_vs_DE} we additionally show the result for all haloes (black line), which we use to define $R_{\rm ta}$. The layout is the same as in the previous figures: each panel corresponds to one combination of $\sigma$ (rows) and $b_\mathrm{c}$ (columns), coloured lines show the median $v_\perp/(H_0\DE)$ of haloes in three mass bins, and shaded bands give the corresponding 95 per cent bootstrap confidence intervals. The dotted horizontal line marks $0$, the dashed horizontal line marks $-1$, and the vertical dotted line marks the turnaround radius $R_{\rm ta}$ of each panel, \textit{i.e.}, the distance at which the curve for all haloes crosses $-1$.

At large distances the ratio tends to zero from below in all panels, so haloes follow the Hubble flow, and it becomes progressively more negative as the filament is approached, until it crosses $-1$ at $R_{\rm ta}$. As mentioned above, we find no dependence on halo mass. The profiles, and in particular $R_{\rm ta}$, depend on the filament parameters. For $\sigma=2.0\hMpc$, $R_{\rm ta}$ is larger ($\sim2.7$--$3.7\hMpc$) than for $\sigma=1.0\hMpc$ ($\sim1.4$--$1.7\hMpc$), and for $\sigma=2.0\hMpc$ it also increases with decreasing $b_\mathrm{c}$, while for $\sigma=1.0\hMpc$ it barely changes with $b_\mathrm{c}$. The behaviour inside $R_{\rm ta}$ differs between the two filament scales. For $\sigma=2.0\hMpc$ the profile goes below $-1$, reaching a minimum at $\sim1.5$--$2\hMpc$ that is lowest for the earliest collapse time ($b_\mathrm{c}=0.8$), so haloes in this region are falling towards the filament in physical terms, and it then increases again towards the axis. For $\sigma=1.0\hMpc$ the profile remains close to $-1$ down to $\sim0.5\hMpc$, so haloes inside $R_{\rm ta}$ have approximately zero total velocity with respect to the filament. In this case the crossing of $-1$ is not sharply defined, and $R_{\rm ta}$ is therefore less robust than for $\sigma=2.0\hMpc$. In the innermost bins the profiles are noisy and the uncertainty bands are wide, as the normalisation amplifies the errors at small distances.

\section{Halo spin and shape near the filament}
\label{sec:spin_shape}

\begin{figure*}
    \includegraphics[width=1.9\columnwidth]{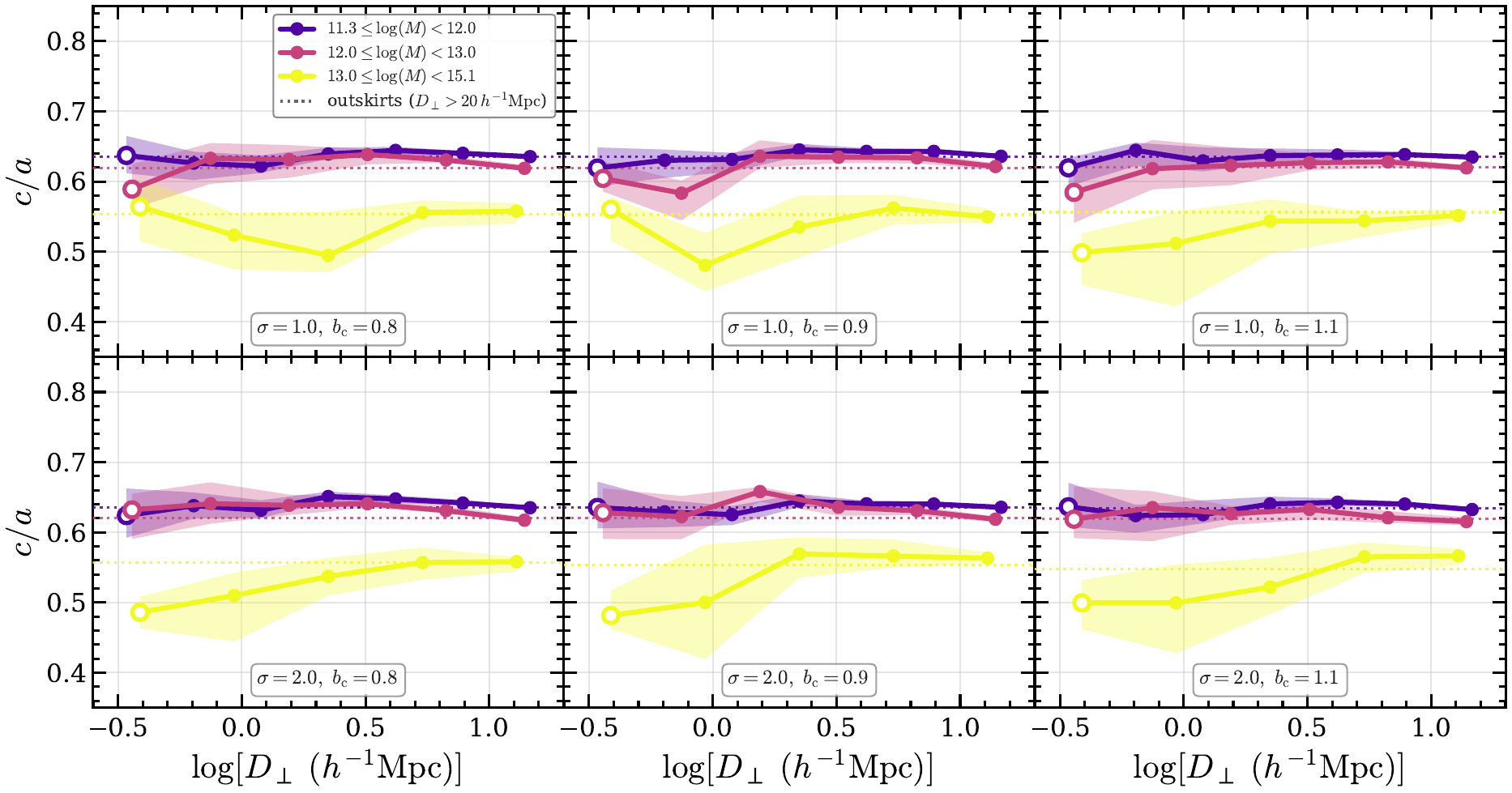}
    \caption{Minor-to-major axis ratio of the halo shape tensor, $c/a$, as a function of \DE. Rows correspond to filament scale $\sigma$ and columns to collapse time $b_\mathrm{c}$. Coloured lines show the results for three halo mass bins, with shaded bands giving the 95 per cent confidence interval from a block bootstrap over the 99 simulations. Dotted lines show the same statistic for haloes in the outskirts of each simulation. The open symbol marks the innermost \DE\ bin, which collects all haloes below the first bin edge.}
    \label{fig:ca_vs_DE}
\end{figure*}

We now turn to two intrinsic properties of haloes that may be affected by the filament: the spin parameter, which measures their degree of rotational support, and their shape, which measures how triaxial they are. Both are studied as a function of the distance to the filament and of halo mass.

\Cref{fig:loglambda_vs_DE} shows the halo spin parameter, $\log_{10}\lambda$, which quantifies the degree of rotational support of a halo, as a function of the perpendicular distance to the filament, \DE. As in the previous figures, each panel corresponds to a combination of filament scale $\sigma$ (rows) and collapse time $b_\mathrm{c}$ (columns). Solid lines show the median in three halo mass bins, shaded bands give the 95 per cent bootstrap confidence intervals, and the open symbol marks the innermost \DE\ bin. Dotted lines show the median for haloes in the outskirts of each simulation ($\DE>20\hMpc$), that is, the value expected far from the filament. Since these reference values depend on halo mass, each mass bin has to be compared with its own dotted line. The same holds for the halo shapes (\cref{fig:ca_vs_DE}), where the differences between mass bins are considerably larger than for the spin parameter.

In all mass bins the spin parameter increases as the filament is approached, departing from the reference value within a few $h^{-1}\mathrm{Mpc}$ of the axis and converging to it at large distances. For $\sigma=1.0\hMpc$ the increase is similar in the three mass bins. Interestingly, for $\sigma=2.0\hMpc$ the amplitude of this increase depends on mass in a non-monotonic way: it is largest for the lowest-mass haloes, still evident for the most massive ones (although with wide uncertainty bands), and considerably weaker for those of intermediate mass. 

\Cref{fig:ca_vs_DE} shows the ratio between the minor and major axes of the halo shape tensor, $c/a$, as a function of \DE, with the same layout as \cref{fig:loglambda_vs_DE}. Lower values of $c/a$ correspond to more triaxial shapes, and $c/a=1$ to spherical haloes.

Even far from the filament, the most massive haloes are markedly more triaxial than lower-mass ones. The shapes of low- and intermediate-mass haloes show no appreciable dependence on the distance to the filament, whereas the most massive haloes become more triaxial as the filament is approached. For $\sigma=2.0\hMpc$ this appears as a monotonic decrease of $c/a$ that extends down to the innermost bin. For $\sigma=1.0\hMpc$ the curve is noisy and always compatible with the value in the outskirts, so we detect no significant dependence of the shapes on the distance. The dependence on $b_\mathrm{c}$ is weak.

\begin{figure*}
    \includegraphics[width=1.85\columnwidth]{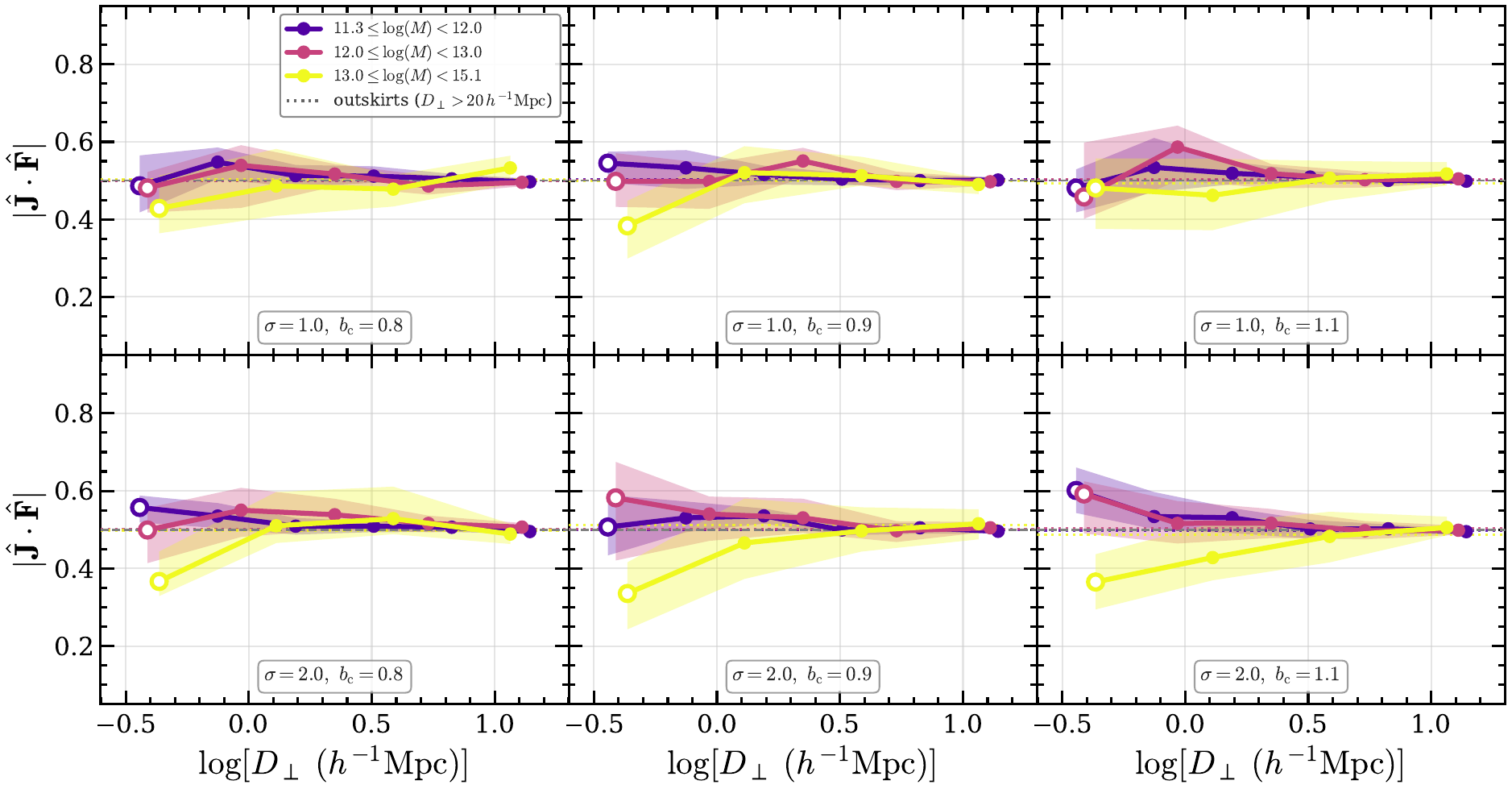}
    \caption{Alignment between the halo angular momentum and the filament axis, $|\JF|$, as a function of the perpendicular distance to the filament, \DE. Rows correspond to filament scale $\sigma$ and columns to collapse time $b_\mathrm{c}$. Coloured lines show the median alignment in three halo mass bins, with shaded bands giving the 95 per cent confidence interval from a block bootstrap over the 99 simulations. The dashed line marks the isotropic value, $|\JF|=0.5$. Dotted lines show the same statistic for haloes in the outskirts of each simulation. The open symbol marks the innermost \DE\ bin, which collects all haloes below the first bin edge.}
    \label{fig:align_JE_FE_vs_DE}
\end{figure*}

Taken together, these results show that the effect of the filament on the halo population depends on both halo mass and filament scale. For $\sigma=2.0\hMpc$, close to the filament axis the most massive haloes are more triaxial, while the lowest-mass haloes are more rotationally supported without any dependence of their shapes on \DE. For $\sigma=1.0\hMpc$, the spin parameter of all haloes increases similarly and the shapes are not considerably affected. In neither case do we find a clear dependence on $b_\mathrm{c}$.

\section{Alignments}
\label{sec:alignments}

In this section we study how the orientation of haloes is related to the filament. We first measure the present-day alignment of the halo spin and of its major axis with the filament axis (\cref{sec:align_present}), and then compare the direction of the angular momentum at the present time with that in the initial conditions (\cref{sec:align_evol_AM}).

\subsection{Alignments with the filament axis}
\label{sec:align_present}

We first characterise the orientation of haloes relative to the filament axis at $z=0$, through the direction of their angular momentum and of the major axis of their shape.

In \cref{fig:align_JE_FE_vs_DE} we show the alignment between the halo angular momentum and the filament axis, quantified by $|\JF|=|\cos\theta|$, where $\theta$ is the angle between the two directions, as a function of \DE. A value of 0.5 corresponds to an isotropic distribution of orientations, values below 0.5 indicate that the spin tends to be perpendicular to the filament axis, and values above 0.5 indicate that it tends to be parallel to it. The layout and the meaning of the lines, bands and open symbol are the same as in the previous figures. The dashed horizontal line marks the isotropic value, and the dotted lines, which show the haloes in the outskirts of each simulation, lie on top of it for all mass bins, as expected for haloes that are far from the filament.

A clear mass dependence is observed close to the filament axis. The spin of the most massive haloes is preferentially perpendicular to the filament direction, with median values below the isotropic expectation at small \DE, and the signal progressively vanishes as \DE\ increases. This trend is particularly clear for the larger filament scale, $\sigma=2.0\hMpc$, where the perpendicular alignment is found for all values of $b_\mathrm{c}$. For $\sigma=1.0\hMpc$ the signal is weaker and mostly restricted to the innermost distance bin, and it is only found for the filaments that have already collapsed on the scale $\sigma$, $b_\mathrm{c}=0.8$ and $0.9$. For $b_\mathrm{c}=1.1$ no preferential alignment is detected. Low- and intermediate-mass haloes, on the other hand, are compatible with an isotropic distribution of spin orientations at all distances, with the only hint of a parallel alignment appearing in the innermost bin for $\sigma=2.0\hMpc$ and $b_\mathrm{c}=1.1$. At large \DE, the median alignment of all mass bins tends towards the isotropic value, in agreement with the outskirts.

\begin{figure*}
    \includegraphics[width=1.85\columnwidth]{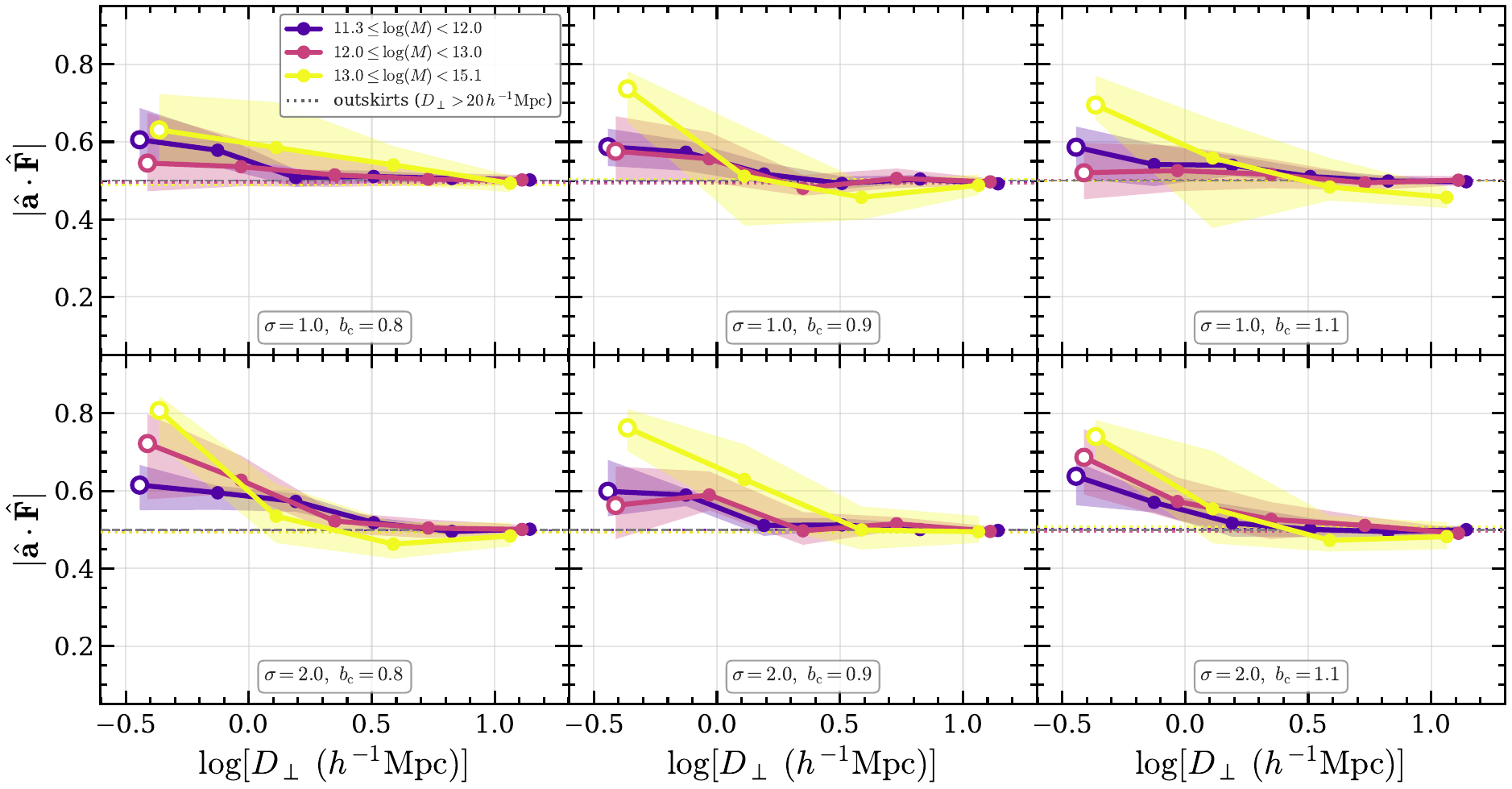}
    \caption{Alignment between the major axis of the halo shape and the filament axis, $|\AEFE|$, as a function of the perpendicular distance to the filament, \DE. Rows correspond to filament scale $\sigma$ and columns to collapse time $b_\mathrm{c}$. Coloured lines show the median alignment in three halo mass bins, with shaded bands giving the 95 per cent confidence interval from a block bootstrap over the 99 simulations. The dashed line marks the isotropic value, $|\AEFE|=0.5$. Dotted lines show the same statistic for haloes in the outskirts of each simulation. The open symbol marks the innermost \DE\ bin, which collects all haloes below the first bin edge.}
    \label{fig:align_AE_FE_vs_DE}
\end{figure*}

\begin{figure*}
    \includegraphics[width=1.9\columnwidth]{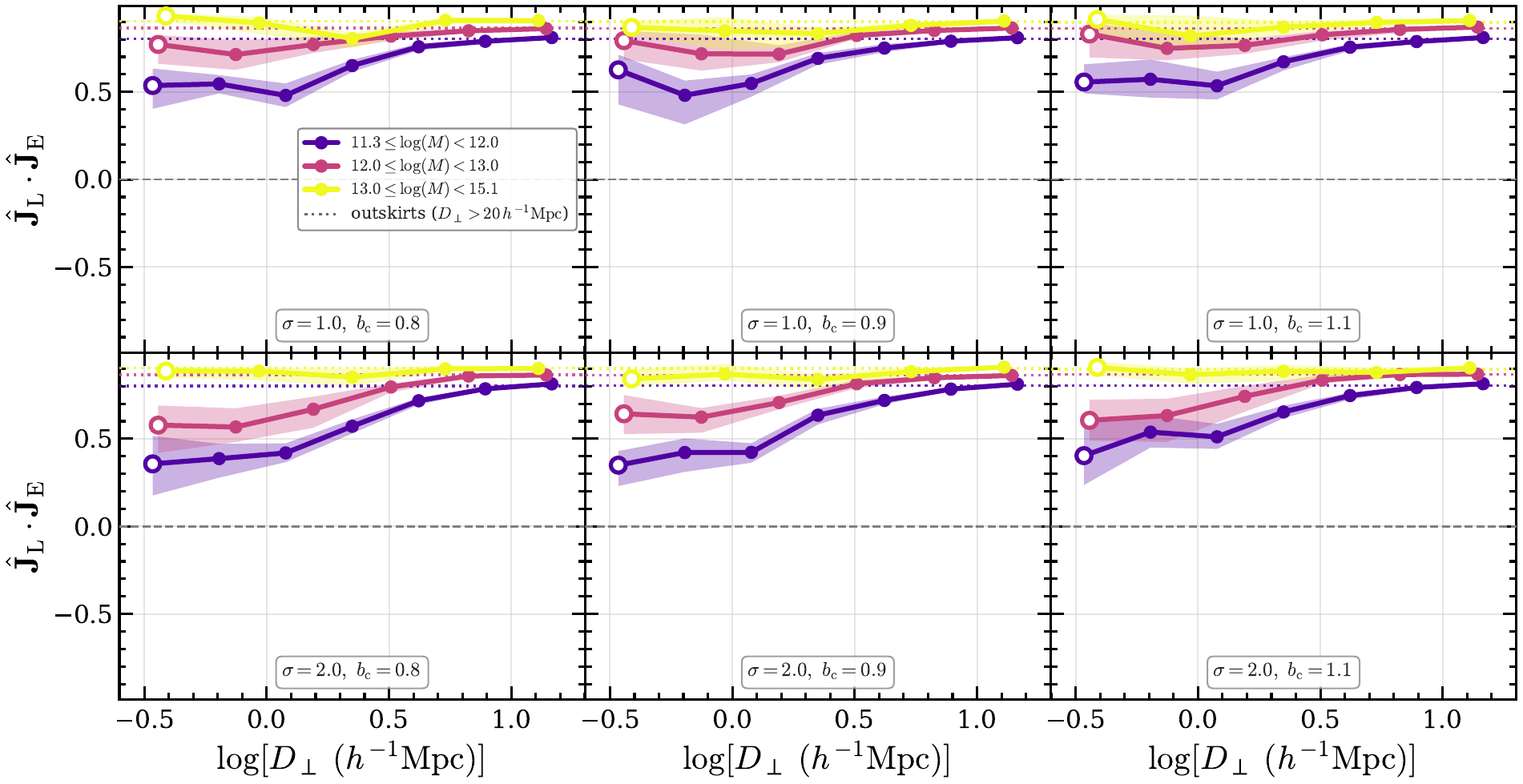}
    \caption{Alignment between the Lagrangian ($z=63$) and Eulerian ($z=0$) angular momentum directions of the same haloes, \JLJE, as a function of the perpendicular distance to the filament, \DE. Rows correspond to filament scale $\sigma$ and columns to collapse time $b_\mathrm{c}$. Coloured lines show the median alignment in three halo mass bins, with shaded bands giving the 95 per cent confidence interval from a block bootstrap over the 99 simulations. The dashed line marks $\JLJE=0$. Dotted lines show the same statistic for haloes in the outskirts of each simulation. The open symbol marks the innermost \DE\ bin, which collects all haloes below the first bin edge.}
    \label{fig:align_JL_JE_vs_DE}
\end{figure*}

In \cref{fig:align_AE_FE_vs_DE} we show the alignment between the major axis of the halo shape and the filament axis, quantified by $|\AEFE|=|\cos\theta|$, as a function of \DE. As in the previous figure, a value of 0.5 corresponds to an isotropic distribution of orientations, while values above (below) 0.5 indicate that the major axis tends to be parallel (perpendicular) to the filament axis. The layout, the dashed isotropic line, the dotted lines for the haloes in the outskirts and the open symbol are the same as in \cref{fig:align_JE_FE_vs_DE}.

Close to the filament axis, haloes of all masses show a preferential alignment of their major axis with the filament direction, with median values above the isotropic expectation. The signal extends beyond the innermost bin and progressively decreases with \DE, reaching the isotropic value at large distances, in agreement with the outskirts. For $\sigma=2.0\hMpc$ the alignment is clearly stronger and depends on halo mass, with the most massive haloes being the most aligned with the filament. This ordering with mass is not found for $b_\mathrm{c}=0.9$, so it is not systematic across the three values of $b_\mathrm{c}$, and we do not find a clear dependence on $b_\mathrm{c}$ otherwise. For $\sigma=1.0\hMpc$ the signal is weaker for all mass bins, with the low- and intermediate-mass haloes only slightly above the isotropic value, and no clear ordering with mass. Interestingly, the most massive haloes close to the filament axis tend to have their spin perpendicular to the filament and their major axis parallel to it, as shown in \cref{fig:align_JE_FE_vs_DE,fig:align_AE_FE_vs_DE}.

\subsection{Evolution of the angular momentum direction}
\label{sec:align_evol_AM}

To quantify how much the direction of the halo angular momentum changes between the initial conditions and the present time, we compare its direction at $z=63$ with that at $z=0$. We restrict this comparison to the angular momentum because, at $z=63$, the particles that will form a halo are not yet a collapsed object, so the shape measured on them does not have a precise meaning in relation to the shape of the halo at $z=0$. In addition, the principal axes of the shape tensor are identified independently at each epoch and do not necessarily correspond to the same axis at different times, whereas the angular momentum is a well-defined vector at any epoch.

In \cref{fig:align_JL_JE_vs_DE} we show the correlation between the direction of the halo angular momentum in the initial conditions ($z=63$), $\JL$, and at the present time ($z=0$), $\hat{\mathbf{J}}_{\rm E}$, quantified by $\JLJE$, as a function of \DE, which is always measured at $z=0$. Unlike the alignments with the filament axis, this statistic is not an absolute value and ranges from $-1$ to $1$: $\JLJE=1$ indicates that the direction of the angular momentum has been preserved, $\JLJE=0$ that the two directions are uncorrelated, and $\JLJE=-1$ that it has been reversed. The layout and the meaning of the lines, bands and open symbol are the same as in the previous figures, and the dashed line marks $\JLJE=0$. As for the spin parameter and the halo shapes, the dotted lines, which show the haloes in the outskirts of each simulation, depend on halo mass, so each mass bin has to be compared with its own.

In all panels the median $\JLJE$ is positive, so haloes of all masses retain a memory of the direction of their initial angular momentum, but the degree of preservation depends on halo mass and on the distance to the filament. The most massive haloes are consistent with their reference values at all \DE: they retain a high correlation with the initial direction that does not depend on the distance to the filament. Low-mass haloes, in contrast, show a lower correlation than their reference close to the filament, which increases with \DE\ until it converges to the reference at large distances, and intermediate-mass haloes behave similarly with a smaller departure. As a consequence, the dependence on mass observed close to the filament progressively weakens with increasing \DE. The departure from the reference is considerably more pronounced for $\sigma=2.0\hMpc$, where both low- and intermediate-mass haloes lose a substantial part of the memory of their initial direction, while for $\sigma=1.0\hMpc$ it is weaker and mostly restricted to the low-mass bin. We find no clear systematic dependence on $b_\mathrm{c}$. {For the most massive haloes, the median $\JLJE\approx0.9$ corresponds to a typical change of $\sim25^\circ$ in the direction of the angular momentum, which does not depend on \DE. This change is systematic only close to the filament, where the spins end up preferentially perpendicular to it (\cref{fig:align_JE_FE_vs_DE}), while in the outskirts they remain isotropic. In low- and intermediate-mass haloes, in contrast, the change close to the filament is considerably larger ($\sim55$--$70^\circ$) and has no preferred sense with respect to it.}

\section{Summary and conclusions}
\label{sec:conclusions}

We have studied how the kinematics, spin, shape and orientation of dark matter haloes depend on the properties of the filament in which they are embedded, using a suite of constrained GADGET-4 simulations based on the caustic skeleton formalism. In each simulation, a filament of prescribed scale $\sigma$, collapse time $b_\mathrm{c}$ and orientation is imposed at the centre of the box, and we run 99 realisations per parameter combination reusing the same random seeds across combinations. This paired design allows us to attribute the differences between combinations to the filament properties rather than to the surrounding environment, and to quantify the dependence of each halo property on the perpendicular distance to the filament, \DE, and on halo mass. Our main results are the following:

\begin{itemize}
\item \textbf{The filament scale is the main parameter.} The $\sigma=2.0\hMpc$ filaments are longer and wider and dominate the centre of the box, whereas the $\sigma=1.0\hMpc$ filaments are thinner and less dense (\cref{fig:grid_stacked_den}). The imprint on halo properties described below is clearer and extends to larger distances for $\sigma=2.0\hMpc$.
\item \textbf{Infall kinematics.} Haloes of all masses fall towards the filament axis independently of their mass, more strongly and with a larger turnaround radius for $\sigma=2.0\hMpc$ (\cref{fig:vperp_vs_DE,fig:vperp_hubble_vs_DE}). The motion along the axis does depend on mass: the most massive haloes move towards the centre of the filament, while low- and intermediate-mass haloes very close to the axis tend to move away from it (\cref{fig:vpar_vs_DE}).
\item \textbf{Spin and shape depend on the distance to the filament differently for different masses.} Haloes of all masses have higher spin parameters, \textit{i.e.}, more rotational support, closer to the filament than farther from it, but only the most massive haloes are also more triaxial closer to the filament, while the shapes of low- and intermediate-mass haloes do not depend on the distance (\cref{fig:loglambda_vs_DE,fig:ca_vs_DE}).
\item \textbf{Orientation.} Close to the filament axis, the major axis of haloes of all masses is preferentially parallel to the filament, and the spin of the most massive haloes is preferentially perpendicular to it, while the spin of low- and intermediate-mass haloes is mostly isotropic (\cref{fig:align_JE_FE_vs_DE,fig:align_AE_FE_vs_DE}).
\item \textbf{Memory of the initial spin.} The most massive haloes largely retain the direction of their initial angular momentum at all distances, whereas low- and intermediate-mass haloes lose part of it close to the filament (\cref{fig:align_JL_JE_vs_DE}).
\item \textbf{The collapse time is a modulator.} The formation time has a weaker effect than the length scale on the haloes. The formation time mostly affects the infall strength for $\sigma=2.0\hMpc$ and the orientation-related signals (\cref{fig:vperp_hubble_vs_DE,fig:align_JE_FE_vs_DE}), while the spin parameter, the halo shapes and the memory of the initial spin direction show no clear dependence on it.
\end{itemize}

The collapse time changes the filaments more subtly than their scale. The core of the average filament is slightly more extended for earlier collapse, but the triangular morphology of the surrounding walls, characteristic of D$_4$ caustics and set by the orientation of the initial constraints, is better preserved for filaments that have not yet collapsed on the scale $\sigma$ at $z=0$ (\cref{fig:grid_stacked_den}). The halo mass function is the same for all parameter combinations (\cref{fig:mass_function}), so the filament properties do not change the overall abundance of haloes, but rather how they are distributed and how they behave. That the imprint on halo properties is clearer for the larger filament scale is in line with studies that identify filaments at different smoothing scales, in which trends such as the growth of halo concentration towards the filaments are only clear for the larger scale \citep{Zhang+:2025}, and with the dependence of the mass of the spin flip on the thickness of the filament \citep{Punya+:2018, Punya+:2021}, although those works characterise filaments differently from ours.

Regarding the kinematics, the infall perpendicular to the filament increases with earlier collapse for $\sigma=2.0\hMpc$. Inside the turnaround radius, haloes around $\sigma=2.0\hMpc$ filaments fall towards the filament in physical terms, while around $\sigma=1.0\hMpc$ filaments they have approximately zero total velocity with respect to it. The stronger infall onto the larger filaments agrees with the maximum infall velocity of stacked filaments increasing with their mass per unit length \citep{Odekon+:2022}, and the infall itself with the collapse of matter towards filament spines found in other simulations \citep{Pereyra+:2020, Rost+:2021}. We also find that the infall perpendicular to the filament does not depend on halo mass, while orbit-tracking studies find lower maximum velocities for more massive or older haloes at a given initial distance \citep{Jhee+:2022}; the comparison is not direct, since they follow the orbits of haloes from fixed initial distances and attribute the trend mainly to age. Along the filament axis, the infall of the most massive haloes towards the centre is especially clear at intermediate distances, while low- and intermediate-mass haloes very close to the axis move along it away from the centre of the filament, that is, from the saddle point towards the nodes. This agrees with the alignment of halo velocities with the filament axis \citep{ForeroRomero+:2014, Punya+:2018}, with the flow of matter along filaments into clusters \citep{Rost+:2021} and with the split infall observed in filaments between pairs of clusters, where the velocity along the filament changes sign near its midpoint \citep{Yao+:2026}. The dependence of this motion on halo mass has, to our knowledge, few precedents.

The dependence of the spin parameter on mass for $\sigma=2.0\hMpc$ is non-monotonic: the increase is largest for the lowest-mass haloes, still evident for the most massive ones, and considerably weaker for those of intermediate mass. The most massive haloes are more triaxial than lower-mass ones even far from the filament, and they become more triaxial as the filament is approached for $\sigma=2.0\hMpc$, while for $\sigma=1.0\hMpc$ the shape signal is noisy and consistent with a weak effect. Hence, for the most massive haloes the variations of rotational support and shape with the distance to the filament occur together, whereas for low- and intermediate-mass haloes the filament modifies the spin without modifying the shape. The increase of the spin parameter towards the filament agrees with simulations in which the spin of haloes grows as they approach filaments \citep{Zhang+:2025} and with the higher spins found closer to filaments in observations \citep{Liu&Rong:2026}, but the mass dependence we find, and in particular its non-monotonic behaviour, has few precedents. The greater triaxiality of the most massive haloes close to the filament is consistent with haloes with stronger filamentary accretion being more elongated and more aligned with their filaments, with the major-axis alignment slightly stronger in more massive hosts \citep{Morinaga&Ishiyama:2020}, whereas, as far as we know, the absence of a shape signal in low- and intermediate-mass haloes has not been tested before.

The alignment signals are clearer for $\sigma=2.0\hMpc$. For this scale the perpendicular alignment of the spin of the most massive haloes is found for all $b_\mathrm{c}$ and extends over a broader range of distances, while for $\sigma=1.0\hMpc$ it is weaker and restricted to the innermost bin. The alignment of the major axis with the filament is ordered with mass for $\sigma=2.0\hMpc$, except for $b_\mathrm{c}=0.9$. Taken together, the most massive haloes are elongated along the filament and rotate about an axis perpendicular to it, in agreement with the alignment of major axes with filaments \citep[e.g.][]{Zhang+:2009, Punya+:2018, Morinaga&Ishiyama:2020} and with the perpendicular spins of high-mass haloes of the spin flip \citep[e.g.][]{AragonCalvo+:2007, Codis+:2012, Punya+:2018}. For lower-mass haloes the literature is less uniform: their spins are reported to be preferentially parallel to the filament \citep[e.g.][]{Zhang+:2009, Trowland+:2013, Punya+:2018}, mostly perpendicular \citep{Morinaga&Ishiyama:2020}, or close to random at $z=0$ \citep{Lopez+:2025}, and our mostly isotropic spins, with only a hint of parallel alignment, fall within this range. Since the mass of the flip and the strength of the alignments depend on how filaments are identified \citep{Libeskind+:2018, Rost+:2020}, a more precise comparison would require the same filament definition. The dependence of these signals on the scale of the filament has few precedents beyond the dependence of the mass of the flip on its thickness \citep{Punya+:2018, Punya+:2021}. The loss of memory of the initial spin direction in low- and intermediate-mass haloes is also more marked for $\sigma=2.0\hMpc$. Previous work has shown that the direction of the spin deviates from the fixed direction predicted by tidal torque theory and drifts towards perpendicularity with respect to the filament \citep{Lopez+:2021, Lopez:2024, Punya+:2021}, that the spins of lower-mass haloes can become parallel at late times \citep{Trowland+:2013}, and that major mergers can reorient spins \citep{Tobar+:2026}. {Our measurement of the angle between the initial and final directions is complementary. For the most massive haloes, the typical change of $\sim25^\circ$ does not depend on the distance to the filament, but only close to it does it have a preferred sense, towards perpendicularity: far from the filament their spins remain isotropic, so the filament is responsible for a small but systematic drift, in agreement with \citet{Lopez+:2021, Lopez+:2025, Punya+:2021}. This drift does not come from the initial conditions: in TTT the spin is preferentially perpendicular to the first eigenvector of the tidal tensor and only very weakly aligned with the third one, that is, with the filament axis \citep{Porciani+:2002b}. It can be due to anisotropic accretion or to secondary torques, such as in the anisotropic evolution model of \citet{Lopez:2024}. In low- and intermediate-mass haloes, in contrast, the change is much larger close to the filament and has no preferred sense, which randomises the spin direction at $z=0$.}

The dependence on the collapse time is limited to specific cases. The perpendicular alignment of the spin of the most massive haloes around $\sigma=1.0\hMpc$ filaments is only found for filaments that have already collapsed on the scale $\sigma$ ($b_\mathrm{c}=0.8$ and $0.9$), while the only hint of a parallel alignment of the spin of low- and intermediate-mass haloes appears for $\sigma=2.0\hMpc$ filaments that have not yet collapsed on that scale ($b_\mathrm{c}=1.1$). To our knowledge, the dependence of halo properties on the formation time of the filament has not been explored before. The closest results are that filaments of different lengths follow different evolutionary paths \citep{GalarragaEspinosa+:2024} and that the mass loss of haloes around filaments depends on filament density \citep{Jhee+:2022}, so these results have few precedents.

The non-monotonic dependence of the spin parameter on mass for $\sigma=2.0\hMpc$ suggests that the process responsible for the higher spin parameters close to the filament is not the same in low- and high-mass haloes. If a single process were acting on all haloes, modulated by mass, a monotonic dependence would be expected. Instead, the excess of spin close to the filament decreases from the lowest-mass to the intermediate-mass haloes and increases again for the most massive haloes, as if a second process started to dominate beyond a certain mass. The other properties we have measured support this view, since each regime has its own signature. In lower-mass haloes the higher spin is not accompanied by a change in shape, but it comes with a partial loss of the memory of the initial spin direction and, in the innermost bin, with a motion away from the centre of the filament along its axis, which could point to strong perturbations from the non-linear dynamics inside the filament, such as tidal interactions or flybys with more massive neighbours. In the most massive haloes, the higher spin goes together with a more triaxial shape, an elongation along the filament axis {and a largely preserved initial spin direction, with a systematic drift towards perpendicularity to the filament, which is consistent with haloes that grow mainly by accreting matter along the filament.} It is tempting to relate the mass at which both regimes meet to the mass range of the spin flip, where the preferential orientation of the spin with respect to the filament changes, although our results do not allow us to establish this connection.

The dependence of the alignment signals on the formation time may reflect the role of shell crossing. The parallel alignment of the spin of low- and intermediate-mass haloes is only seen before the filament has collapsed on the scale $\sigma$, and it could be erased once shell crossing takes place along the filament, in the same way that the triangular morphology of the surrounding walls is progressively lost for earlier collapse times. This would make the collapse time a control parameter not of how much haloes are affected, but of which orientations survive.

Our results have some limitations. In a box of $50\hMpc$ the haloes in the outskirts are still falling towards the filament, so the reference for the infall velocity is not neutral, although it is for the other properties we study. We also explore only two filament scales and three collapse times, and our simulations contain only dark matter. Within these limits, the paired design shows that the scale of the filament, together with halo mass, sets the extent and the amplitude of its imprint on halo properties, and that the collapse time determines which of the orientation signals are present.

{The constrained approach opens several directions for future work. Since the filament is imposed in the initial conditions, we can modify its position and orientation with respect to the surrounding large-scale structure while keeping the rest of the initial conditions fixed. This would allow us to follow how the same haloes respond as their distance to the filament, and the direction in which it lies, change, in the spirit of the controlled experiments of \citet{Storck+:2024}, who moved a halo with respect to its filament while keeping its initial conditions fixed.
\\
Intermediate snapshots would let us follow the evolution of haloes and filaments, and relate the reorientation of the spins to the merger and accretion histories of individual haloes and to the formation time of the filament \citep[e.g.][]{Tobar+:2026, Jhee+:2026}. They would also allow us to test whether the mass of the spin flip, which has been found to depend on the thickness of the filament in simulations \citep{Punya+:2018, Punya+:2021}, also depends on the scale and the collapse time of the filament. Including baryons in hydrodynamical simulations would connect these results with the spins of galaxies \citep{Punya+:2019, Welker+:2020} and with the properties of galaxies found in umbilic filaments \citep{Hertzsch+:2026b}. Extending the same approach to a wider range of filament scales and collapse times, and to the imposition of other caustics of the catastrophe-theory classification, would show how general the dependences found here are.}

\section*{Acknowledgements}
This work has been partially supported by the Argentine \emph{Consejo Nacional de Investigaciones Científicas y Técnicas} (CONICET). This work used computational resources from UNC Supercómputo (CCAD) – Universidad Nacional de Córdoba (https://supercomputo.unc.edu.ar), which are part of SNCAD, República Argentina. B.H. is supported by a Science and Technology Funding Council (STFC) PhD studentship. J.F. is supported by a Postdoctoral Fellowship at National Taiwan University funded by the National Science and Technology Council (NSTC) 114-2923-M-002-011-MY5 Max Planck-IAS-NTU Center for Particle Physics, Cosmology and Geometry.

\section*{Data Availability}
 
The simulation data and halo catalogues underlying this article will be shared on reasonable request to the corresponding author.

\bibliographystyle{mnras}
\bibliography{bibliografia} 


\bsp	
\label{lastpage}
\end{document}